\documentclass[conference,10pt]{IEEEtran}
\usepackage{amsmath,amssymb,amsthm,booktabs,array,url,graphicx}
\newtheorem{theorem}{Theorem}
\newtheorem{proposition}{Proposition}
\newtheorem{lemma}{Lemma}
\theoremstyle{definition}
\newtheorem{example}{Example}
\theoremstyle{plain}
\newcommand{\F}{\mathbb F}
\newcommand{\rk}{\operatorname{rank}}
\newcommand{\wt}{\operatorname{wt}}
\newcommand{\row}{\operatorname{im}}
\newcommand{\Ker}{\operatorname{ker}}
\newcommand{\im}{\operatorname{im}}
\newcommand{\cZ}{\mathbb Z}
\newcommand{\defeq}{\triangleq}

\title{Modular Design of Sparse Quantum CSS Codes with Improved Minimum Distance}
\author{\IEEEauthorblockN{Roxana Smarandache\IEEEauthorrefmark{1}, Vahid Nourozi\IEEEauthorrefmark{2}, and David G. M. Mitchell\IEEEauthorrefmark{2}}
\IEEEauthorblockA{\IEEEauthorrefmark{1}Department of Mathematics, University of Notre Dame, Notre Dame, IN, USA\\
\texttt{rsmarand@nd.edu}}
\IEEEauthorblockA{\IEEEauthorrefmark{2}Klipsch School of Electrical and Computer Engineering, New Mexico State University, Las Cruces, NM, USA\\
\texttt{\{nourozi,dgmm\}@nmsu.edu}}}
\begin{document}
\maketitle
\begin{abstract}
We develop a modular approach to the design of sparse quantum Calderbank--Shor--Steane (CSS) codes from affine permutations that increases the minimum distance while preserving the length, dimension, check weights, and girth. Using the Chinese remainder theorem (CRT), we change selected translations in the affine permutation blocks while preserving CSS orthogonality. We determine which logical operators of a smaller quotient code remain nontrivial upon repetition and derive congruences that exclude prescribed low weight configurations. Applying this approach to Kasai's code C10 of length 9216 and dimension 4612, with column weight~3, row weight~12 and girth~8, we obtain two codes, B and D, with minimum distances 28 and 24, respectively. The distance of B exceeds those of Kasai's codes C9 and C10 by four and six, respectively. In both B and D the lightest nontrivial proper repetition has weight 32, so the repetition test alone does not determine the distance. We also construct a $[[10800,5404,24]]$ code using left and right group actions and establish $28\leq d_Q\leq48$ for Kasai's affine code of length 18432 and dimension 9220. Joint belief propagation (BP) simulations show comparable waterfall performance for the four codes of length 9216.
\end{abstract}
\section{Introduction}
The construction of quantum low-density parity-check (QLDPC) codes with high rate, large minimum distance, and sparse parity-check matrices has received considerable attention~\cite{MacKayMitchisonMcFadden}. The hypergraph-product construction of Tillich and Z\'emor~\cite{TillichZemor} established the existence of QLDPC codes with positive rate and minimum distance growing as the square root of the block length. More recently, Panteleev and Kalachev~\cite{PanteleevKalachev2022} proved the existence of asymptotically good QLDPC codes through the lifted-product construction, in which both the dimension and the minimum distance can grow linearly with the block length. Alongside these theoretical developments, generalized bicycle codes~\cite{KP,PanteleevKalachev2021} and bivariate bicycle codes~\cite{Bravyi2024} have demonstrated the potential of algebraically structured QLDPC codes for finite length applications.

An important question is to what extent design principles that have been successful for classical LDPC codes can also be used in the quantum setting. In classical coding theory, arrays of permutation matrices provide considerable flexibility in controlling the short cycles of Tanner graphs. In the quantum setting, however, the two parity-check matrices $H_X$ and $H_Z$ of a binary Calderbank--Shor--Steane (CSS) code~\cite{CalderbankShor,Steane} cannot be designed independently, since they must satisfy
\(
 H_XH_Z^T=0.
\)
Many algebraic constructions guarantee this condition by using commuting permutation matrices or sums of such matrices. In particular, when the constituent permutation matrices are circulant, the resulting codes have a quasi-cyclic structure~\cite{HagiwaraImai}. This approach simplifies the algebraic construction and allows compact descriptions of the check matrices, but the commutativity requirement also restricts the available choices of permutations and can impose structural limitations on girth~\cite{Fossorier} and minimum distance~\cite{MitchellSmarandacheCostello}. Replacing circulant matrices by general or affine permutation matrices removes some of these limitations~\cite{KomotoKasai,KasaiAPM}.

Kasai~\cite{Kasai2026} proposed a different approach based on an important observation: if the desired parity-check matrices are obtained by retaining only some of the rows of two larger parent arrays, it is not necessary to require the entire parent arrays to be orthogonal. In fact, imposing this stronger condition may be detrimental to minimum distance. A discarded row that is orthogonal to the retained checks of the opposite type but is not in the corresponding stabilizer space gives a logical operator of weight equal to that of the discarded row. With affine permutation matrices, this construction gives codes of length 9216 and dimension 4612 with column weight~3, row weight~12 and girth~8. Two such codes are listed in~\cite{KasaiCatalogue}, which we denote by C9 and C10 following~\cite{KasaiWitness}. The published code C9 has favorable iterative decoding performance~\cite{Kasai2026} and minimum distance $d_Q=24$~\cite{HZ}. For C10, the catalogue~\cite{KasaiCatalogue} listed the bounds $20\leq d_Q\leq48$.

Upper bounds on the minimum distance of a given code can be found by searching for logical operators that are constant on residue classes within each block~\cite{KasaiWitness}. Other approaches use explicit extensions to increase distance~\cite{Extensions}, covers to construct sparse CSS codes from polynomial data~\cite{Covers}, and lifts by nonabelian group actions in which only the retained rows need to be orthogonal~\cite{GALA}. An interesting research question is how much the minimum distance can be increased by changing the affine permutations while keeping the length, dimension, column weight, row weight and girth fixed.

In this paper, we develop a modular approach to increasing the minimum distance of such affine constructions while keeping the length, dimension, column weight, row weight and girth fixed. We keep the size of the permutation matrices fixed, change the translations of the affine permutations modulo one factor of this size, and use smaller quotient codes to choose among the candidates. To do this, we determine when a logical operator of a quotient code becomes a stabilizer upon repetition, a distinction that matters for even repetition factors. We also show that the pairs of positions that meet the same checks give equations in the affine coefficients, so that changing the coefficients to make these equations inconsistent rules out an entire prescribed configuration. Applying this approach to C10, for which we establish that $d_Q=22$, we construct a code B with $d_Q=28$ and the same length, dimension, column weight, row weight and girth as C9 and C10. Its distance exceeds those of C9 and C10 by four and six, respectively. For C9, none of the choices of the six $G$ translations modulo 3 that preserve girth~8 gives a distance larger than 24.

Our two redesigns, B and D, illustrate both the usefulness and the limitations of this approach. The lightest nontrivial proper repetition has weight 32 in both codes, yet their minimum distances are 28 and 24, respectively. We also use left and right group actions to construct a $[[10800,5404,24]]$ code in which only one cross pair of constituent permutations fails to commute, compared with distance 20 for an affine code with the same length, dimension, check weights and girth, and establish $28\leq d_Q\leq48$ for a known affine code of length 18432 and dimension 9220. Joint belief propagation (BP) simulations show comparable waterfall performance for the four codes of length 9216.

Sections~\ref{sec:background} and~\ref{sec:modular} describe Kasai's construction and the modular choices it allows. Sections~\ref{sec:reduced} and~\ref{sec:exclusion} develop the repetition and configuration tests, which we apply in Section~\ref{sec:fixed}. Section~\ref{sec:further} gives examples at larger lengths and summarizes the parameters in Table~\ref{tab:maincodes}. Section~\ref{sec:decoding} compares the four codes of length 9216. The Appendix describes the distance searches and the configuration census.
\section{Background and notation}\label{sec:background}
In this section, we introduce the notation and mathematical background needed for our constructions. 

For a binary CSS code with check matrices $H_X,H_Z$ having $n$ columns and satisfying $H_XH_Z^T=0$, the number of encoded qubits is $k=n-\rk H_X-\rk H_Z$. Throughout, vectors are written as rows, and the binary inner product is $\langle u,v\rangle=uv^T$. For a binary matrix $H$ with $n$ columns, we write $\row H$ for the subspace of $\F_2^n$ spanned by its rows, and $\Ker H=\{v\in\F_2^n\mid Hv^T=0\}=(\row H)^\perp$ for its kernel.
The minimum weights of nontrivial $X$-type and $Z$-type logical operators are
\begin{align*}
 d_X&=\min_{v\in\Ker H_Z\setminus\row H_X}\wt(v),\\
 d_Z&=\min_{v\in\Ker H_X\setminus\row H_Z}\wt(v),
\end{align*}
respectively, and the minimum distance of the code is $d_Q=\min(d_X,d_Z)$.
Note that a low weight vector in $\Ker H_X$ or $\Ker H_Z$ may be a stabilizer and need not represent a nontrivial logical operator.

We now describe Kasai's construction~\cite{Kasai2026}. We begin with the two parent matrices
\begin{equation}\label{eq:Kasai}
 F=\sum_{i=0}^5 S^i\otimes F_i,\qquad
 G=\sum_{i=0}^5 S^i\otimes G_i,
\end{equation} 
where $\otimes$ denotes the Kronecker product, $F_i,G_i$ are $N\times N$ permutation matrices, and $S$ is the $6\times6$ cyclic shift matrix defined by $e_jS^T=e_{j-1}$ for the standard basis vectors $e_0,\ldots,e_5$ of $\F_2^6$, with indices taken modulo six. Thus $S^6=I_6$, and the $(r,j)$ block of $F$ is $F_{j-r}$. Similarly, the $(r,j)$ block of $G$ is $G_{j-r}$. We denote the lift size by $N$.\footnote{This corresponds to the parameter $P$ in Kasai's original construction~\cite{Kasai2026}.} Both parent matrices have size $6N\times6N$.

Kasai retains the first three block rows of each parent array. To describe this selection, let $E=[I_{3N}\ \ 0_{3N\times3N}]$ be the $3N\times6N$ matrix that selects these rows. The two check matrices are
\begin{equation}\label{eq:pcKasai}
 H_X=E[F\ \ G],\qquad H_Z=E[G^T\ \ F^T].
\end{equation}
Both have $3N$ rows and $12N$ columns, row weight~12 and column weight~3. In particular, the block length is $n=12N$.

The product of the two check matrices satisfies $H_XH_Z^T=E(FG+GF)E^T$. To see which blocks of $FG+GF$ contribute to this product, write
\[
 FG+GF=\sum_{r=0}^5 S^r\otimes\Psi_r,
\]
where $\Psi_r=\sum_{i=0}^5(F_iG_{r-i}+G_{r-i}F_i)$. All subscripts in this sum are taken modulo six. Since the retained block indices are $0,1,2$, we obtain
\[
 E(FG+GF)E^T=
 \begin{bmatrix}
 \Psi_0&\Psi_1&\Psi_2\\
 \Psi_5&\Psi_0&\Psi_1\\
 \Psi_4&\Psi_5&\Psi_0
 \end{bmatrix}.
\]
We see that the CSS condition holds if and only if $\Psi_0=\Psi_1=\Psi_2=\Psi_4=\Psi_5=0$. There is no condition on $\Psi_3$. This explains why Kasai does not require the entire parent matrices to commute.

Kasai obtains the required cancellations by imposing commutation on selected pairs of constituent permutations~\cite{Kasai2026}. To see how this works, we expand the coefficient with index zero, so that
\[
\begin{aligned}
\Psi_0={}&F_0G_0+G_0F_0+F_1G_5+G_5F_1\\
 +&F_2G_4+G_4F_2+F_3G_3+G_3F_3\\
 +&F_4G_2+G_2F_4+F_5G_1+G_1F_5.
\end{aligned}
\]
Since the matrices are binary, two equal terms sum to zero. Thus, if $F_0$ commutes with $G_0$, $F_1$ with $G_5$, and so on, all six pairs cancel and $\Psi_0=0$. The same argument applies to each of the other required coefficients. For example, to cancel $\Psi_1$ in this way we require $F_0$ to commute with $G_1$, $F_1$ with $G_0$, $F_2$ with $G_5$, and similarly for the remaining pairs. In general, a sufficient condition for CSS orthogonality is
\begin{equation}\label{eq:crt-pairwise}
 F_iG_j=G_jF_i\quad\text{if }i+j\not\equiv3\pmod6,
\end{equation}
for all $0\leq i, j\leq5$. Of the 36 possible pairs $(F_i,G_j)$, this condition requires 30 to commute. The six pairs $(F_i,G_j)$ with $i+j\equiv3\pmod6$, \emph{i.e.},  $(F_0,G_3),(F_1,G_2),(F_2,G_1)$, $(F_3,G_0)$, $(F_4,G_5)$, and $(F_5,G_4)$, need not commute, since their products occur only in $\Psi_3$.

To obtain permutation matrices satisfying \eqref{eq:crt-pairwise}, Kasai uses affine permutations of $\cZ_N=\mathbb Z/N\mathbb Z$. Their advantage is that the commutation relations can be expressed through congruences involving the coefficients of the maps. In the notation used here, his constituent matrices $F_i$ and $G_j$ are induced by the maps
\[
 f_i(x)=a_ix+b_i,\qquad g_j(x)=c_jx+d_j,
\]
respectively, where $a_i,c_j$ are units modulo $N$. Our permutation matrix convention is that $P$ representing a permutation $p$ has $P_{p(x),x}=1$, or equivalently $e_xP^T=e_{p(x)}$. Products act from right to left, so $F_iG_j$ applies $g_j$ first. The two products $F_iG_j$ and $G_jF_i$ correspond to the two compositions 
\begin{align*}
 f_i(g_j(x))&=a_ic_jx+a_id_j+b_i,\\
 g_j(f_i(x))&=c_ja_ix+c_jb_i+d_j.
\end{align*}
Their multipliers $a_ic_j$ are automatically equal. Consequently, $F_iG_j=G_jF_i$ if and only if their constant (or translation) terms agree, or equivalently
\begin{equation}\label{eq:crt-commuting}
 (a_i-1)d_j\equiv(c_j-1)b_i\pmod N.
\end{equation}
In Kasai's construction, these congruences are imposed for the 30 pairs specified in \eqref{eq:crt-pairwise}, but not for the other six. Thus the problem of choosing the constituent permutation matrices is reduced to the problem of choosing their affine coefficients subject to these congruences. 

The above pairing is a sufficient way of cancelling the terms of $\Psi_r$, but it is not the only way. For example, the four terms $F_0G_0$, $G_0F_0$, $F_1G_5$, and $G_5F_1$ in $\Psi_0$ could instead cancel if $F_0G_0=G_5F_1$ and $F_1G_5=G_0F_0$. These alternative equalities do not require the original pairs to commute. Okada and Kasai~\cite{Partition} study such cancellation rules through pair partitions. Here we retain Kasai's selective commutation conditions and exploit the freedom in choosing affine coefficients that satisfy them. In the next section, we show how to do this systematically using the Chinese remainder theorem (CRT).

We recall the CRT in the form used below. If $N=uv$ with $\gcd(u,v)=1$, then $x\mapsto(x\bmod u,\,x\bmod v)$ is a ring isomorphism from $\cZ_N$ to $\cZ_u\times\cZ_v$, where $\cZ_m=\mathbb Z/m\mathbb Z$. In particular, a residue modulo $N$ is uniquely determined by its residues modulo $u$ and modulo $v$, and a congruence holds modulo $N$ if and only if it holds modulo both $u$ and $v$.

\section{Selective orthogonality and modular design}\label{sec:modular}

If we fix the multipliers $a_i,c_j$, the 30 congruences \eqref{eq:crt-commuting}, one for each pair $(i,j)$ specified by \eqref{eq:crt-pairwise}, form a system of linear congruences in the twelve translations $b_0,\ldots,b_5,d_0,\ldots,d_5$. We can solve this system directly modulo $N$ or, alternatively, if $N=uv$ with $\gcd(u,v)=1$, we can solve the system separately modulo $u$ and modulo $v$. We explain in the following why we may change the solution modulo one factor while retaining the original solution modulo the other factor, without violating CSS orthogonality.

Let $N=uv$, where $u,v>1$ and $\gcd(u,v)=1$. For each $m\in\{u,v\}$ and $0\leq i,j\leq5$, let $f_i^{(m)}(x)=a_i^{(m)}x+b_i^{(m)}$ and $g_j^{(m)}(x)=c_j^{(m)}x+d_j^{(m)}$ be affine permutations of $\mathbb Z/m\mathbb Z$, with unit multipliers $a_i^{(m)},c_j^{(m)}$. Suppose that, for every $0\leq i,j\leq5$ with $i+j\not\equiv3\pmod6$,
\[
 (a_i^{(m)}-1)d_j^{(m)}\equiv
 (c_j^{(m)}-1)b_i^{(m)}\pmod m.
\]
By the CRT, there exist coefficients $a_i,b_i,c_j,d_j$, uniquely determined modulo $N$, such that for each $m\in\{u,v\}$,
\begin{align}\label{eq:moduloN}
 a_i&\equiv a_i^{(m)}\pmod m,\quad b_i\equiv b_i^{(m)}\pmod m,\nonumber\\
 c_j&\equiv c_j^{(m)}\pmod m,\quad d_j\equiv d_j^{(m)}\pmod m.
\end{align}
The multipliers $a_i,c_j$ are units modulo $N$ because they are units modulo both $u$ and $v$.
\begin{proposition}[Independent modular design]\label{prop:crt}
Let $N=uv$ with $u,v>1$ coprime. For each $m\in\{u,v\}$ suppose that the multipliers are units and that the affine maps commute modulo $m$ for every pair with $i+j\not\equiv3\pmod6$. Let $F_i,G_j$ be the permutation matrices corresponding to the affine permutations $f_i(x)=a_ix+b_i$ and $g_j(x)=c_jx+d_j$ of $\mathbb Z/N\mathbb Z$, respectively, with coefficients determined by \eqref{eq:moduloN}. Form $F,G,H_X,H_Z$ as in \eqref{eq:Kasai} and \eqref{eq:pcKasai}. Then $H_XH_Z^T=0$.
\end{proposition}
\begin{proof}
For each $m\in\{u,v\}$ and each pair $(i,j)$ with $i+j\not\equiv3\pmod6$, we have
\begin{align*}
 (a_i-1)d_j&\equiv (a_i^{(m)}-1)d_j^{(m)}\\
 &\equiv (c_j^{(m)}-1)b_i^{(m)}\\
 &\equiv (c_j-1)b_i\pmod m.
\end{align*}
Since this congruence holds modulo both $u$ and $v$, and $\gcd(u,v)=1$, we obtain
\[
 (a_i-1)d_j\equiv(c_j-1)b_i\pmod N.
\]
Thus \eqref{eq:crt-commuting} holds for all 30 required pairs, giving \eqref{eq:crt-pairwise} and hence $H_XH_Z^T=0$.
\end{proof}

Table~\ref{tab:affine768} lists the affine coefficients of Kasai's $[[9216,4612,22]]$ benchmark code C10~\cite{KasaiWitness} and those of the two improved codes, denoted by B and D, that we will construct in Section~\ref{sec:fixed}. Notice that only the translations $b_i$ change.

\begin{table}[!t]
\centering
\begin{tabular}{crrrrrr}
\toprule
$i$&0&1&2&3&4&5\\\midrule
$a_i$&557&161&385&737&721&49\\
$b_i$ C10&626&624&704&592&760&264\\
$b_i$ class B&114&112&192&336&760&8\\
$b_i$ class D&114&112&192&336&248&520\\
$c_i$&571&55&229&307&637&121\\
$d_i$&639&681&294&579&234&660\\\bottomrule
\end{tabular}\\~
\caption{Affine coefficients modulo 768 of Kasai's code C10 and the two improved codes B and D.}\label{tab:affine768}
\end{table}

\begin{example}[Modular redesign]\label{ex:modular-redesign} Consider $N=768=256\cdot3$ and the affine coefficients $a_i,b_i,c_j,d_j$ of C10 given in Table~\ref{tab:affine768} (the same procedure applies to any affine construction satisfying \eqref{eq:crt-pairwise}). Each coefficient modulo 768 is uniquely determined by its two residues modulo 256 and modulo 3. We first calculate both residues of every coefficient of the original code. Since the original coefficients satisfy \eqref{eq:crt-commuting} modulo 768, the two sets of residues satisfy the corresponding congruences modulo 256 and modulo 3, respectively.

We now keep all the residues modulo 256 unchanged, together with the residues of the multipliers $a_i,c_j$ modulo 3, and allow only the translations $b_i,d_j$ to vary modulo 3. More precisely, we solve the 30 linear congruences \eqref{eq:crt-commuting} modulo 3 for the translations, with the original multipliers reduced modulo 3. The original translation residues are one solution, but there may be others. For any such solution, we use the CRT to reconstruct each translation modulo 768 from its original residue modulo 256 and its newly selected residue modulo 3. The multipliers remain unchanged modulo 768.

For example, the original translation of $f_0$ in this code is $b_0=626$, and its residues are
\begin{align*}
 b_0&\equiv114\pmod{256}, \quad 
b_0\equiv2\pmod3.
\end{align*}
If a new admissible solution modulo 3 assigns the residue 0 to $b_0$, the reconstructed translation $b_0'$ must satisfy
\begin{align*}
 b_0'&\equiv114\pmod{256}, \quad 
 b_0'\equiv0\pmod3.
\end{align*}
The unique solution modulo 768 is $b_0'=114$. This is the translation used in both of the improved codes constructed later in the paper. To see whether this choice restricts the other translations, we must examine the commutation congruences. In Section~\ref{sec:fixed} we will see that, for C10, all six $b_i$ can in fact be chosen independently modulo 3.

This is where the modification of Kasai's code takes place: the new coefficients define permutations on the same 768 positions, and reduce to exactly the original permutations modulo 256, but can define different permutations modulo 3. By Proposition~\ref{prop:crt}, the new arrays satisfy CSS orthogonality. They also have the same length and check weights as the original arrays. Their ranks, girths and distances, however, need not agree. \hfill$\square$
\end{example}

The question is now how to choose among the admissible translations to improve the distance. The quotient and configuration tests developed below will help us do this.

\section{Logical operators from reduced arrays}\label{sec:reduced}
Suppose we find a logical operator of weight 12 in a smaller code. Repeating its support twice gives a word of weight 24 with zero syndrome in the larger code. Before discarding the larger code on this basis, we need to know whether that word is a stabilizer. For an odd number of copies, every nontrivial reduced logical class remains nontrivial. For an even number, some classes may become trivial. We will see both possibilities at block size 768.

Let $N=sq$, where $q$ is a divisor of $N$ and $s$ is the repetition factor. Unlike the coprime factorization used for the CRT, this factorization does not require $s$ and $q$ to be coprime. Suppose each permutation block induces a permutation on the residue classes modulo $q$, as every affine permutation does. Write $H_X(q),H_Z(q)$ for the reduced arrays. Each original Tanner graph is an $s$-fold cover of the corresponding reduced Tanner graph, so that each variable node and each check node of the reduced graph corresponds to exactly $s$ nodes of the original graph. The permutation blocks give a bijection between the copies of the endpoints of each edge. Thus every edge of the reduced graph lifts to $s$ edges, with exactly one incident to each copy of either endpoint. If the blocks also induce permutations modulo $s$ (as affine permutations do), reduction modulo $s$ gives a $q$-fold cover of the arrays of block size $s$. Here we work with reduction modulo $q$.

Kasai~\cite{KasaiWitness} uses this quotient construction to lift candidate words. Covering graphs have also been used to project and lift logical operators between bivariate bicycle codes and their covers~\cite{SymonsRajputBrowne}. To track their logical classes, we also need the map in the opposite direction. This cover relationship naturally gives two linear maps between the coordinate spaces of the larger and smaller arrays. First define the maps on a single block. For $u\in\F_2^q$ and $v=(v_0,\ldots,v_{s-1})\in\F_2^N$, where the $v_\ell\in\F_2^q$ are consecutive subvectors of length $q$, set
\begin{align*}
 \rho_q &: \F_2^q\longrightarrow\F_2^N, \quad \rho_q(u)=\underbrace{(u,\ldots,u)}_{s\text{ copies}},\\
 \pi_q &: \F_2^N\longrightarrow\F_2^q, \quad  \pi_q( v)=\sum_{\ell=0}^{s-1}v_{\ell}.\end{align*}
The matrices representing these maps with respect to the standard coordinate bases are
\[
 R_q=\begin{bmatrix}I_q&\cdots&I_q\end{bmatrix},\qquad
 \Pi_q=R_q^T,
\]
where $R_q$ is a $q\times N$ matrix containing $s$ copies of $I_q$. Thus
\[
 \rho_q(u)=uR_q,\qquad \pi_q(v)=v\Pi_q.
\]
For any positive integer \(t\), we apply these maps separately to each of the $t$ column blocks to obtain
\[
\begin{aligned}
\rho^{(t)} &: \F_2^{tq}\longrightarrow\F_2^{tN},\\
\pi^{(t)} &: \F_2^{tN}\longrightarrow\F_2^{tq}.
\end{aligned}
\]
More precisely, writing $u=(u_0,\ldots,u_{t-1})\in\F_2^{tq}$, where $u_j\in\F_2^q$, and $v=(v_0,\ldots,v_{t-1})\in\F_2^{tN}$, where $v_j=(v_{j,0},\ldots,v_{j,s-1})\in\F_2^N$ and $v_{j,\ell}\in\F_2^q$ for $j=0,\ldots,t-1$, $\ell=0,\ldots,s-1$, we have
\begin{align*}
\! \rho^{(t)}(u)&\!=\!(\rho_q(u_0),\!\ldots\!,\rho_q(u_{t-1}))\!= \!(u_0R_q,\! \ldots\!, u_{t-1}R_q)\!= \!uR^{(t)}\\
 \!\pi^{(t)}(v)&\!=(\pi_q(v_0),\!\ldots\!,\pi_q(v_{t-1})) 
 =\left(\sum_{\ell=0}^{s-1}v_{0,\ell},\!\ldots\!,
         \sum_{\ell=0}^{s-1}v_{t-1,\ell}\right)\\&= (v_0\Pi_q,\! \ldots,\! v_{t-1} \Pi_q) =v\Pi^{(t)},
\end{align*}
where
\[
R^{(t)}=I_t\otimes R_q,\qquad
\Pi^{(t)}=I_t\otimes\Pi_q=(R^{(t)})^T
\]
are the matrices representing $\rho^{(t)}$ and $\pi^{(t)}$ with respect to the standard coordinate bases. 

We call $\rho^{(t)}$ and $\pi^{(t)}$  the repetition and projection maps, respectively. In particular, $\rho^{(t)}$ is injective, $\pi^{(t)}$ is surjective, and
\begin{align}\label{weight}
 \wt(\rho^{(t)}(u))&=s\wt(u),\\ \label{pi-rho}
 \pi^{(t)}(\rho^{(t)}(u))&=(su_0,\ldots,su_{t-1})=su,
\end{align}
where scalar multiplication in the second identity is over $\F_2$. In addition,
\begin{align}
 \langle\rho^{(t)}(u),v\rangle &= \langle uR^{(t)},v\rangle =\langle u,v(R^{(t)})^T\rangle \\&=\langle u,v\Pi^{(t)}\rangle%
 =\langle u,\pi^{(t)}(v)\rangle.
 \label{eq:repetition-pairing}
\end{align}

\subsection{Compatibility with the check matrices}
Each entry of a reduced word is copied to all the coordinates in one residue class. We can therefore compute the syndrome of the repeated word by first computing the reduced syndrome and then repeating it. The same observation applies to sums of check rows.

\begin{lemma}\label{lem:compat}
Let $N=sq$ and suppose each permutation block respects congruence modulo $q$. For either check matrix $H$, take $u\in\F_2^{12q}$, $w\in\F_2^{3q}$, $v\in\F_2^{12N}$ and $z\in\F_2^{3N}$. Then
\begin{align}
 \rho^{(12)}(u)H(N)^T&=\rho^{(3)}(uH(q)^T),\label{eq:intertwine-transpose}\\
 \rho^{(3)}(w)H(N)&=\rho^{(12)}(wH(q)).\label{eq:intertwine}
\end{align}
The corresponding projection identities are
\begin{align*}
 \pi^{(3)}(vH(N)^T)&=\pi^{(12)}(v)H(q)^T,\\
 \pi^{(12)}(zH(N))&=\pi^{(3)}(z)H(q).
\end{align*}
In particular, the reduced arrays satisfy CSS orthogonality.
\end{lemma}
\begin{proof}
Let $P_N$ represent $f_N$. The induced map $f_q(x\bmod q)=f_N(x)\bmod q$ is surjective because $f_N$ is surjective, and hence is a permutation. Each of the $s$ coordinates in a residue class maps to a distinct coordinate in the image class. Thus $f_N$ and its inverse both carry whole classes bijectively to whole classes. Writing $P_q$ for the reduced permutation matrix, we obtain
\begin{equation}\label{eq:perm-compat}
 R_qP_N^T=P_q^TR_q,\qquad R_qP_N=P_qR_q.
\end{equation}
Applying these identities block by block and summing gives \eqref{eq:intertwine-transpose} and \eqref{eq:intertwine}. Transposing the matrix identities gives the projection formulas since $\Pi^{(t)}=(R^{(t)})^T$.

For any $w\in\F_2^{3q}$, the two repetition identities give
\begin{align*}
 \rho^{(3)}(wH_X(q)H_Z(q)^T)
 &=\rho^{(3)}(w)H_X(N)H_Z(N)^T=0.
\end{align*}
Injectivity of $\rho^{(3)}$ proves the claim.
\end{proof}

\begin{example}[Repetition and projection for $N=6$ and $q=3$]
For $u=(a,b,c)$ and $v=(d,e,f,g,h,i)$ we have
\begin{align*}
 \rho_3(u)&=(a,b,c,a,b,c),\\
 \pi_3(v)&=(d+g,e+h,f+i).
\end{align*}
Each entry of $u$ occurs twice, so $\pi_3(\rho_3(u))=0$ even though $\rho_3$ is injective. If $C_m$ represents the shift $x\mapsto x+1$ modulo $m$, then
\begin{align*}
 \rho_3(u)C_6^T&=(c,a,b,c,a,b)=\rho_3(uC_3^T),\\
 \pi_3(vC_6^T)&=(f+i,d+g,e+h)=\pi_3(v)C_3^T.
\end{align*}
We can also see what happens to a check row. Repeating the first row of $C_3$ gives the sum of the first and fourth rows of $C_6$,
\[
 (0,0,1,0,0,1)=(0,0,0,0,0,1)+(0,0,1,0,0,0).
\]
Projecting either of these two rows gives $(0,0,1)$.
\end{example}

By \eqref{eq:intertwine-transpose} and injectivity of $\rho^{(3)}$, a repeated word lies in $\Ker H(N)$ if and only if the original word lies in $\Ker H(q)$. The identities for check rows give
\begin{align*}
 \rho^{(12)}(\row H(q))&\subseteq\row H(N),\\
 \pi^{(12)}(\row H(N))&=\row H(q),
\end{align*}
where equality follows from surjectivity of $\pi^{(3)}$. Thus repetition takes reduced stabilizers to stabilizers, and projection maps the original stabilizer space onto the reduced one.

\subsection{Repeated words as logical operators}
We are interested in logical operators of the original code that can be obtained by repeating words of the reduced code. We first recall how two words can represent the same logical operator. With our row vector convention, $\row H$ consists of the words $aH$. For $m\in\{q,N\}$, CSS orthogonality gives
\begin{align*}
 (aH_Z(m))H_X(m)^T&=aH_Z(m)H_X(m)^T=0,\\
 (bH_X(m))H_Z(m)^T&=bH_X(m)H_Z(m)^T=0
\end{align*}
for all $a,b\in\F_2^{3m}$. Hence
\[
 \row H_Z(m)\subseteq\Ker H_X(m),\quad
 \row H_X(m)\subseteq\Ker H_Z(m).
\]
Two words in $\Ker H_X(m)$ represent the same $Z$-logical operator if and only if they differ by a $Z$-stabilizer. Similarly, two words in $\Ker H_Z(m)$ represent the same $X$-logical operator if and only if they differ by an $X$-stabilizer. For $u\in\Ker H_X(m)$ and $w\in\Ker H_Z(m)$, let
\begin{align*}
 [u]_{Z,m}&=u+\row H_Z(m),\\
 [w]_{X,m}&=w+\row H_X(m)
\end{align*}
be their classes in $\Ker H_X(m)/\row H_Z(m)$ and $\Ker H_Z(m)/\row H_X(m)$, respectively. In particular,
\begin{equation}\label{eq:zero-Z-class}
\begin{aligned}
 \relax [u]_{Z,m}=[0]_{Z,m}&\iff u\in\row H_Z(m),\\
 [w]_{X,m}=[0]_{X,m}&\iff w\in\row H_X(m).
\end{aligned}
\end{equation}
Thus the maps $u\mapsto[u]_{Z,m}$ and $w\mapsto[w]_{X,m}$ have kernels $\row H_Z(m)$ and $\row H_X(m)$, respectively. We now ask what happens if we first repeat the word and then take its class in the original code.

\begin{proposition}\label{prop:induced-repetition}
Repetition defines linear maps from words of the reduced code to logical classes of the original code, given by
\begin{equation}\label{eq:word-repetition}
\begin{aligned}
 \widetilde{\rho}_Z:\Ker H_X(q)
 &\longrightarrow \Ker H_X(N)/\row H_Z(N),\\
 u&\longmapsto [\rho^{(12)}(u)]_{Z,N},\\
 \widetilde{\rho}_X:\Ker H_Z(q)
 &\longrightarrow \Ker H_Z(N)/\row H_X(N),\\
 w&\longmapsto [\rho^{(12)}(w)]_{X,N}.
\end{aligned}
\end{equation}
Moreover,
\begin{equation}\label{eq:stabilizer-inclusions}
\begin{aligned}
 \row H_Z(q)&\subseteq\Ker\widetilde{\rho}_Z,\\
 \row H_X(q)&\subseteq\Ker\widetilde{\rho}_X.
\end{aligned}
\end{equation}
Consequently, repetition induces well-defined linear maps on logical classes, given by
\begin{equation}\label{eq:induced-repetition}
\begin{aligned}
 \overline{\rho}_Z:\ \Ker H_X(q)/\row H_Z(q)
 &\longrightarrow\Ker H_X(N)/\row H_Z(N),\\
[u]_{Z,q}&\longmapsto[\rho^{(12)}(u)]_{Z,N},\\[2pt]
 \overline{\rho}_X:\ \Ker H_Z(q)/\row H_X(q)
 &\longrightarrow\Ker H_Z(N)/\row H_X(N),\\
 [w]_{X,q}&\longmapsto[\rho^{(12)}(w)]_{X,N}.
\end{aligned}
\end{equation}
\end{proposition}
\begin{proof}
Let $u\in\Ker H_X(q)$ and $w\in\Ker H_Z(q)$. By \eqref{eq:intertwine-transpose},
\begin{align*}
 \rho^{(12)}(u)H_X(N)^T
 &=\rho^{(3)}(uH_X(q)^T)=\rho^{(3)}(0)=0,\\
 \rho^{(12)}(w)H_Z(N)^T
 &=\rho^{(3)}(wH_Z(q)^T)=\rho^{(3)}(0)=0.
\end{align*}
Thus $\rho^{(12)}(u)\in\Ker H_X(N)$ and $\rho^{(12)}(w)\in\Ker H_Z(N)$, so both classes in \eqref{eq:word-repetition} are defined. Repetition and the maps taking words to their classes are linear. For example, for $u,u'\in\Ker H_X(q)$,
\begin{align*}
 \widetilde{\rho}_Z(u+u')
 &=[\rho^{(12)}(u)+\rho^{(12)}(u')]_{Z,N}\\
 &=[\rho^{(12)}(u)]_{Z,N}+[\rho^{(12)}(u')]_{Z,N}\\
 &=\widetilde{\rho}_Z(u)+\widetilde{\rho}_Z(u').
\end{align*}

To prove \eqref{eq:stabilizer-inclusions}, let $u=aH_Z(q)$ and $w=bH_X(q)$, where $a,b\in\F_2^{3q}$. By \eqref{eq:intertwine} and \eqref{eq:zero-Z-class},
\begin{align*}
 \rho^{(12)}(u)&=\rho^{(12)}(aH_Z(q))=\rho^{(3)}(a)H_Z(N)\in\row H_Z(N)\\&\Longleftrightarrow[\rho^{(12)}(u)]_{Z,N}=[0]_{Z,N},\\
 \rho^{(12)}(w)&=\rho^{(12)}(bH_X(q))=\rho^{(3)}(b)H_X(N)\in\row H_X(N)\\&\Longleftrightarrow[\rho^{(12)}(w)]_{X,N}=[0]_{X,N}.
\end{align*}
It follows that $\row H_Z(q)\subseteq\Ker\widetilde{\rho}_Z,$ and $ \row H_X(q)\subseteq\Ker\widetilde{\rho}_X.$

We still need to show that the images in \eqref{eq:induced-repetition} are independent of the representatives. Suppose $[u']_{Z,q}=[u]_{Z,q}$. Then $u'+u=aH_Z(q)$ for some $a\in\F_2^{3q}$. Hence
\begin{align*}
 \rho^{(12)}(u')+\rho^{(12)}(u)
&=\rho^{(12)}(u'+u)=\rho^{(12)}(aH_Z(q))\\
 &=\rho^{(3)}(a)H_Z(N)\in\row H_Z(N)\\
 &\Longrightarrow [\rho^{(12)}(u')]_{Z,N}=[\rho^{(12)}(u)]_{Z,N}.
 \end{align*}
Similarly, if $[w']_{X,q}=[w]_{X,q}$, %
 then $[\rho^{(12)}(w')]_{X,N}=[\rho^{(12)}(w)]_{X,N}$. This proves that both maps are well defined. Their linearity follows from that of the maps in \eqref{eq:word-repetition}, since addition of classes is given by addition of representatives.
\end{proof}

By \eqref{eq:word-repetition} and \eqref{eq:induced-repetition},
\begin{align*}
 \overline{\rho}_Z([u]_{Z,q})&=\widetilde{\rho}_Z(u),\\
 \overline{\rho}_X([w]_{X,q})&=\widetilde{\rho}_X(w).
\end{align*}
Since each class has a representative, the two maps on each side have the same image. We denote these images by $L_Z^{(s)}$ and $L_X^{(s)}$, respectively. More explicitly,
\begin{align*}
 L_Z^{(s)}&=\im\overline{\rho}_Z=\im\widetilde{\rho}_Z\\
 &=\{[\rho^{(12)}(u)]_{Z,N}\mid u\in\Ker H_X(q)\},\\
 L_X^{(s)}&=\im\overline{\rho}_X=\im\widetilde{\rho}_X\\
 &=\{[\rho^{(12)}(w)]_{X,N}\mid w\in\Ker H_Z(q)\}.
\end{align*}
Since $[x]_{Z,N}=x+\row H_Z(N)$, we may also write
\[
 L_Z^{(s)}=\bigl(\rho^{(12)}(\Ker H_X(q))+\row H_Z(N)\bigr)
 /\row H_Z(N).
\]

\subsection{Logical words that repeat to stabilizers}
Is it possible for a nontrivial logical operator of the
reduced code to become a stabilizer upon repetition?
On the $Z$ side, we are asking whether there exists a
nonzero logical class
\[
 [u]_{Z,q}\in\Ker H_X(q)/\im H_Z(q)
\]
such that
\[
 \overline{\rho}_Z([u]_{Z,q})
 =[\rho^{(12)}(u)]_{Z,N}=[0]_{Z,N}.
\]
Equivalently, we are asking whether
\[
 \Ker\overline{\rho}_Z\neq\{[0]_{Z,q}\},
\]
that is, whether $\overline{\rho}_Z$ fails to be injective. Since
\[
 \overline{\rho}_Z([u]_{Z,q})
 =\widetilde{\rho}_Z(u),
\]
and $[u]_{Z,q}\neq[0]_{Z,q}$ if and only if
$u\notin\im H_Z(q)$, this is equivalent to asking
whether the first inclusion in
\eqref{eq:stabilizer-inclusions} is strict, \emph{i.e.},
\[
 \im H_Z(q)\subsetneq\Ker\widetilde{\rho}_Z.
\]
This can happen even though $\rho^{(12)}$ is injective,
since $\rho^{(12)}(u)$ may be a nonzero stabilizer.
Indeed, $\wt(\rho^{(12)}(u))=s\wt(u)>0$.

Therefore, the set of words of interest is
\[
 \left\{u\in\Ker H_X(q)\setminus\im H_Z(q)
 \mid \rho^{(12)}(u)\in\im H_Z(N)\right\},
\]
and the corresponding set of nonzero logical classes is
\[
 \Ker\overline{\rho}_Z\setminus\{[0]_{Z,q}\}.
\]

Since $\row H_Z(N)=(\Ker H_Z(N))^\perp$, the inner product identity \eqref{eq:repetition-pairing} gives, for every $u\in\F_2^{12q}$,
\begin{equation}\label{eq:repeated-stabilizer}
\begin{aligned}
 &\rho^{(12)}(u)\in\row H_Z(N)\\
 &\iff \langle\rho^{(12)}(u),v\rangle=0
       \quad\text{for all }v\in\Ker H_Z(N)\\
 &\iff \langle u,\pi^{(12)}(v)\rangle=0
       \quad\text{for all }v\in\Ker H_Z(N)\\
 &\iff u\in\bigl(\pi^{(12)}(\Ker H_Z(N))\bigr)^\perp \iff  u\in C_0,
 \end{aligned}
\end{equation}
where
 $C_0\defeq\bigl(\pi^{(12)}(\Ker H_Z(N))\bigr)^\perp$. Let $C_1\defeq\Ker H_X(q)$.
The distinction is now between two tests on $u$. Membership in $C_1$ tests whether the repeated word has zero syndrome. Membership in $C_0$ tests whether it is a stabilizer. We will use the gap between these two spaces to measure the minimum weight of a nontrivial repetition.

\subsection{Repetition logicals and relative distance} For the two theorems below we write $\rho=\rho^{(12)}$ and $\pi=\pi^{(12)}$. The two code lengths are $n_q=12q$ and $n=12N$. For the ranks at the reduced and original sizes, respectively, we use
\begin{align*}
 r_X(q)&=\rk H_X(q),& r_Z(q)&=\rk H_Z(q),\\
 r_X(N)&=\rk H_X(N),& r_Z(N)&=\rk H_Z(N).
\end{align*}
The reduced and original quantum dimensions are $k(q)=n_q-r_X(q)-r_Z(q)$ and $k(N)=n-r_X(N)-r_Z(N)$, respectively. The two logical distances of the reduced code are
\begin{align*}
 d_Z(q)&=\min_{u\in\Ker H_X(q)\setminus\row H_Z(q)}\wt(u),\\
 d_X(q)&=\min_{u\in\Ker H_Z(q)\setminus\row H_X(q)}\wt(u).
\end{align*}
\begin{theorem}[Repetition logicals and relative distance]\label{th:repetition}
Let $D_Z\defeq\pi(\Ker H_Z(N))$. With $C_0=D_Z^\perp$ and $C_1=\Ker H_X(q)$ as defined above, we have
\begin{gather*}
 \row H_Z(q)\subseteq C_0\subseteq C_1,\\
 \Ker\widetilde{\rho}_Z=C_0,\\
 \Ker\overline{\rho}_Z=C_0/\row H_Z(q),\\
 L_Z^{(s)}\cong C_1/C_0,\\
 \dim L_Z^{(s)}=\dim D_Z-r_X(q).
\end{gather*}
Moreover,
\[
 \dim\Ker\overline{\rho}_Z
 =\dim C_0-r_Z(q)
 =k(q)-\dim L_Z^{(s)}. %
\]
The minimum weight among nontrivial $Z$-logical operators of the form $\rho(u)$ is
\begin{equation}\label{eq:relative}
 d_Z^{(s)}=s\min_{u\in C_1\setminus C_0}\wt(u)\ge s d_Z(q).
\end{equation}
The minimum of an empty set is interpreted as infinity. 

The corresponding results for \(X\)-logical operators are obtained by interchanging \(X\) and \(Z\) throughout.  %
\end{theorem}
\begin{proof}
We first show that the set of words that repeat to stabilizers, characterized in \eqref{eq:repeated-stabilizer}, is contained in $C_1$. Let $u\in C_0$. By \eqref{eq:repeated-stabilizer}, $\rho(u)\in\im H_Z(N)$. Hence $\rho(u)=aH_Z(N)$ for some $a\in\F_2^{3N}$. By \eqref{eq:intertwine-transpose} and CSS orthogonality,
\begin{align*}
 \rho^{(3)}(uH_X(q)^T)
 &=\rho(u)H_X(N)^T\\
 &=aH_Z(N)H_X(N)^T=0.
\end{align*}
Since $\rho^{(3)}$ is injective, $uH_X(q)^T=0$. Thus $u\in\Ker H_X(q)=C_1$, proving $C_0\subseteq C_1$.

We now use the map on words defined in \eqref{eq:word-repetition}. By \eqref{eq:zero-Z-class} and \eqref{eq:repeated-stabilizer},
\begin{align*}
 \Ker\widetilde{\rho}_Z
 &=\{u\in C_1\mid [\rho(u)]_{Z,N}=[0]_{Z,N}\}\\
 &=\{u\in C_1\mid \rho(u)\in\im H_Z(N)\}\\
 &=C_1\cap C_0=C_0.
\end{align*}
The first inclusion in \eqref{eq:stabilizer-inclusions} therefore gives
\[
 \im H_Z(q)\subseteq\Ker\widetilde{\rho}_Z=C_0\subseteq C_1.
\]
In particular, the reduced words representing nonzero classes that become trivial upon repetition form the set
\begin{align*}
 (C_1\setminus\im H_Z(q))\cap C_0
 &=(C_1\cap C_0)\setminus\im H_Z(q)\\
 &=C_0\setminus\im H_Z(q).
\end{align*}
To obtain the entire kernel of the induced map, we include the zero class as well. Since $\overline{\rho}_Z([u]_{Z,q})=\widetilde{\rho}_Z(u)$ by \eqref{eq:induced-repetition} and \eqref{eq:word-repetition}, we have
\begin{align*}
 \Ker\overline{\rho}_Z
 &=\{[u]_{Z,q}\mid u\in\Ker\widetilde{\rho}_Z\}\\
 &=\{[u]_{Z,q}\mid u\in C_0\}\\
 &=C_0/\im H_Z(q).
\end{align*}
Since $\overline{\rho}_Z$ has domain of dimension $k(q)$ and image $L_Z^{(s)}$, rank--nullity gives the last equality below. Indeed,
\begin{align*}
 \dim\Ker\overline{\rho}_Z
 &=\dim C_0-r_Z(q)\\
 &=\dim C_1-r_Z(q)-(\dim C_1-\dim C_0)\\
 &=k(q)-\dim L_Z^{(s)}.
\end{align*}

The two maps have the same image $L_Z^{(s)}$. Applying the first isomorphism theorem to the map on words gives
\[
 L_Z^{(s)}=\im\widetilde{\rho}_Z
 \cong C_1/\Ker\widetilde{\rho}_Z=C_1/C_0.
\]
By rank--nullity, $\dim C_1=n_q-r_X(q)$. Since $C_0=D_Z^\perp$ in $\F_2^{n_q}$, $\dim C_0=n_q-\dim D_Z$. Hence
\begin{align*}
 \dim L_Z^{(s)}&=\dim C_1-\dim C_0\\
 &=(n_q-r_X(q))-(n_q-\dim D_Z)\\
 &=\dim D_Z-r_X(q).
\end{align*}

From the set of all nontrivial reduced $Z$-logical representatives we remove precisely those that repeat to stabilizers. Since $\im H_Z(q)\subseteq C_0\subseteq C_1$, the remaining set is
\begin{align*}
 &(C_1\setminus\im H_Z(q))\setminus(C_0\setminus\im H_Z(q))\\
 &\qquad=(C_1\setminus\im H_Z(q))\setminus C_0=C_1\setminus C_0.
\end{align*}
Each $u$ in this set gives a repeated representative of weight $\wt(\rho(u))=s\wt(u)$. Moreover,
\[
 C_1\setminus C_0\subseteq\Ker H_X(q)\setminus\im H_Z(q).
\]
Thus, minimizing over the repeated representatives, we obtain, using \eqref{weight}, that
\begin{align*}
 d_Z^{(s)}
 &=\min_{u\in C_1\setminus C_0}\wt(\rho(u))\\
 &=s\min_{u\in C_1\setminus C_0}\wt(u)\\
 &\ge s\min_{u\in\Ker H_X(q)\setminus\im H_Z(q)}\wt(u)
 =s\,d_Z(q),
\end{align*}
as claimed in \eqref{eq:relative}.

The proof for \(X\)-logical operators follows by interchanging \(X\) and \(Z\).
\end{proof}
In terms of the two nested codes, $C_1$ consists of the
words that repeat to words with zero syndrome, and $C_0$
consists of those that repeat to stabilizers. Thus, the
reduced $Z$-logical classes that become trivial upon
repetition are precisely the classes in $C_0/\im H_Z(q)$.
We will use the dimension formula for
$\Ker\overline{\rho}_Z$ in Section~\ref{sec:fixed} to
count how many independent logical classes are lost
upon repetition.%

\subsection{Twofold cover} We now suppose $N=2q$, so $s=2$. To give an example of how \eqref{eq:relative} works, suppose $d_Z(q)\ge16$. Then \eqref{eq:relative} gives $d_Z^{(2)}\ge2d_Z(q)\ge32$. If instead we find a reduced $Z$-logical operator $u$ of weight 12, its repetition has weight 24. By \eqref{eq:repeated-stabilizer}, it remains nontrivial precisely when there exists a $v\in\Ker H_Z(N)$ such that
\(
 \langle u,\pi^{(12)}(v)\rangle
 =\langle\rho^{(12)}(u),v\rangle=1.
\) %

The bound in \eqref{eq:relative} concerns only repeated representatives. We next ask how large the subspaces of repeated logical classes can be.

\begin{theorem}[Dimension conservation for a twofold cover]\label{th:twofold}
If $N=2q$, then
\begin{align}
 \dim L_Z^{(2)}&=n_q-r_Z(N)+r_Z(q)-r_X(q),\\
 \dim L_X^{(2)}&=n_q-r_X(N)+r_X(q)-r_Z(q).
\end{align}
Consequently $\dim L_X^{(2)}+\dim L_Z^{(2)}=k(N)$. The two dimensions equal $k(N)/2$ if and only if
\[
 r_X(N)-2r_X(q)=r_Z(N)-2r_Z(q).
\]
\end{theorem}
\begin{proof}
Since $s=2$, from \eqref{pi-rho} we have\[
 \pi(\rho(u))=2u=0,
\]
and hence $\im\rho\subseteq\Ker\pi$.
Since $\rho$ is injective and $\pi$
is surjective, we have
\begin{align*}
 \dim\im\rho&=n_q,\\
 \dim\Ker\pi&=2n_q-n_q=n_q.
\end{align*}
Therefore,
\[
 \Ker\pi=\im\rho.
\]
By \eqref{eq:intertwine-transpose} and injectivity of $\rho^{(3)}$,
\begin{align*}
 \Ker H_Z(N)\cap\Ker\pi
 &=\{\rho(u)\mid \rho(u)H_Z(N)^T=0\}\\
 &=\{\rho(u)\mid uH_Z(q)^T=0\}\\
 &=\rho(\Ker H_Z(q)).
\end{align*}
Since $\rho$ is injective, this intersection has dimension $n_q-r_Z(q)$.
Consider the restriction of $\pi$ to
$\Ker H_Z(N)$,
\[
 \pi |_{\Ker H_Z(N)}:
 \Ker H_Z(N)\longrightarrow\F_2^{12q}.
\]
By definition,
\[
 \im\bigl(\pi |_{\Ker H_Z(N)}\bigr)
 =\pi(\Ker H_Z(N))=D_Z,
\]
and, as shown above,
\begin{align*}
 \Ker\bigl(\pi |_{\Ker H_Z(N)}\bigr)
 &=\Ker H_Z(N)\cap\Ker\pi\\
 &=\rho (\Ker H_Z(q)).
\end{align*}
Therefore, by the rank--nullity theorem,
\begin{align*}
 \dim D_Z
 &=\dim\Ker H_Z(N)
   -\dim\rho(\Ker H_Z(q))\\
 &=\dim\Ker H_Z(N)-\dim\Ker H_Z(q)\\
 &=(n-r_Z(N))-(n_q-r_Z(q))\\
 &=n_q-r_Z(N)+r_Z(q),
\end{align*}
where the second equality follows from the injectivity
of $\rho$ and the last from $n=2n_q$.
Substituting this expression for $\dim D_Z$ into $\dim L_Z^{(2)}=\dim D_Z-r_X(q)$ from Theorem~\ref{th:repetition} gives the first equality. Applying the same rank--nullity argument to $D_X=\pi(\Ker H_X(N))$ and using $\dim L_X^{(2)}=\dim D_X-r_Z(q)$ gives the second equality. Adding the two dimensions gives $k(N)$. Equating them gives the stated balance condition.
\end{proof}

If $k(N)>0$, the equality $\dim L_X^{(2)}+\dim L_Z^{(2)}=k(N)$ shows that at least one of these two spaces is nonzero. Yet for $u\in\Ker H_X(q)$ and $v\in\Ker H_Z(q)$, \eqref{eq:repetition-pairing} gives
\begin{align*}
 \langle\rho(u),\rho(v)\rangle
 &=\langle u,\pi(\rho(v))\rangle=\langle u,2v\rangle=0.
\end{align*}
Thus the two spaces are orthogonal under the CSS logical pairing. Our objective is to increase the minimum weight of the nontrivial repeated representatives.
\subsection{Odd and even repetition factors}
For {\em odd} $s$, we can also use the projection of the row space established above. Indeed, if $\rho(u)\in\row H_Z(N)$, then
\begin{align*}
 u&=\pi(\rho(u))
  \in\pi(\row H_Z(N))=\row H_Z(q).
\end{align*}
Together with the first inclusion of Theorem~\ref{th:repetition}, this gives $C_0=\row H_Z(q)$ on the $Z$ side. Applying the same argument on the $X$ side gives
\[
 d_Z^{(s)}=s\,d_Z(q),\qquad d_X^{(s)}=s\,d_X(q).
\]
For even $s$, $\pi(\rho(u))=0$ for every $u$. We can still decide whether the repeated word is a stabilizer by testing its inner products as in \eqref{eq:repeated-stabilizer}.

\subsection{Which reductions need to be tested?}
For the affine arrays we can reduce modulo every divisor of $N$. Suppose $q\mid q'\mid N$. A word obtained by repetition from size $q$ is constant within each column block on the residue classes modulo $q$. It is therefore constant on the residue classes modulo $q'$ as well. In other words, we can first repeat the word $q'/q$ times and then repeat the resulting word $N/q'$ times. If the final word represents a nontrivial logical operator, the intermediate word must also be a nontrivial logical operator, since repetition takes stabilizers to stabilizers.

Consequently, to test all proper repetitions it suffices to consider $q'=N/p$ for the distinct primes $p$ dividing $N$. For a target distance $D$, we only need to test reduced words of weight $w$ with $pw<D$. For example, at $N=768$ the two reductions are $384$ and $256$. A smaller divisor can still be useful in finding a witness. The weight 40 logical operator for class B in Section~\ref{sec:fixed} is obtained by repeating a weight 10 word at size 192 four times. Equivalently, it is the twofold repetition of a weight 20 word at size 384.

\section{Excluding low weight configurations}\label{sec:exclusion}
The repetition results provide a screening method: by studying smaller codes we can identify low weight logical operators obtained by repetition and discard undesirable choices of coefficients. However, a code that passes this screen may still contain low weight logical operators without this structure. We therefore develop a complementary method for excluding prescribed low weight configurations. It extends the familiar permutation product conditions for cycles in Tanner graphs to entire configurations of kernel coordinates.

Let $H$ be either check matrix, with permutation block $P_{r,j}$ in block row $r\in\{0,1,2\}$ and block column $j\in\{0,\ldots,11\}$. 
In the affine case, let $P_{r,j}$ be induced by
the permutation $y\mapsto a_{r,j}y+b_{r,j}$.
For $H_X$, we have
\[
 (a_{r,j},b_{r,j})\in
 \{(a_i,b_i),(c_i,d_i)\mid 0\leq i\leq5\}.
\]
For $H_Z$, since the permutation blocks are
transposes of the constituent permutation matrices
and $P^T=P^{-1}$, we have
\[
\begin{aligned}
 (a_{r,j},b_{r,j})\in\{&
 (a_i^{-1},-a_i^{-1}b_i),\\
 &(c_i^{-1},-c_i^{-1}d_i)
 \mid 0\leq i\leq5\}.
\end{aligned}
\]
Label the nonzero positions of a weight $w$ vector by $(j_i,y_i)$, $i=1,\ldots,w$, where $j_i$ identifies its column block and $y_i\in\cZ_N$ its coordinate within that block. Several positions may belong to the same column block. Each position meets exactly one check in each block row. If the vector is in $\Ker H$, every check meets an even number of its nonzero positions. Hence in each block row these positions can be partitioned into pairs meeting the same check. For example, a check meeting four support positions $1,2,3,4$ permits the three pairings $12|34$, $13|24$, and $14|23$. All must be considered when enumerating possible patterns. The degree here counts support positions, not the weight of the check row.

Let $M_r$ be a partition of $\{1,\ldots,w\}$ into unordered pairs for each $r=0,1,2$. A prescribed labelled pairing pattern is
\begin{align}\label{gamma}
 \Gamma=(j_1,\ldots,j_w;M_0,M_1,M_2).
\end{align}
The unknowns are $y_1,\ldots,y_w$. A pair $\{i,k\}\in M_r$ meets the same check exactly when
\begin{equation}\label{eq:pair-matrix}
 e_{y_i}P_{r,j_i}^T=e_{y_k}P_{r,j_k}^T,
\end{equation}
where $e_y$ is the standard coordinate vector. Equivalently,
\[
 e_{y_k}=e_{y_i}(P_{r,j_k}^{-1}P_{r,j_i})^T.
\]
For example, in block row zero of $H_X$, positions in column blocks 0 and 7 meet the same check if $e_{y_1}F_0^T=e_{y_2}G_1^T$. For two positions paired in both rows $r$ and $s$, the familiar four-cycle condition is that the permutation represented by $P_{s,j_i}^{-1}P_{s,j_k}P_{r,j_k}^{-1}P_{r,j_i}$ fixes coordinate $y_i$. To describe a kernel support, however, we must impose pairings in all three block rows simultaneously.

\subsection{Permutation products and a common fixed point}
Construct a graph on the $w$ position labels, joining $i$ and $k$ by an edge labelled $r$ whenever $\{i,k\}\in M_r$. Parallel edges occur when the same two positions are
paired in different block rows, corresponding to a $4$-cycle in the Tanner graph. In particular, if the Tanner graph has girth at least~6, the pairing graph
of any kernel support is simple. Each vertex has one incident edge of each label. In a connected component choose a spanning tree and a root with coordinate $t$. Along the unique tree path to vertex $i$, repeated application of \eqref{eq:pair-matrix} gives $e_{y_i}=e_tQ_i^T$, with $Q_i$ a product of permutation matrices and inverses and $Q_{\rm root}=I_N$. Every edge outside the tree, oriented from $i$ to $k$
and labelled $r$, must also satisfy
\eqref{eq:pair-matrix}. Since
\[
 e_{y_i}=e_tQ_i^T,\qquad e_{y_k}=e_tQ_k^T,
\]
we obtain
\begin{align*}
 e_tQ_i^TP_{r,j_i}^T
 &=e_tQ_k^TP_{r,j_k}^T,\\
 e_t(P_{r,j_i}Q_i)^T
 &=e_t(P_{r,j_k}Q_k)^T.
\end{align*}
Multiplying both sides on the right by
$(P_{r,j_k}Q_k)^{-T}$ gives
\begin{equation}\label{eq:fixed-point}
 e_t(Q_k^{-1}P_{r,j_k}^{-1}P_{r,j_i}Q_i)^T=e_t.
\end{equation}
Geometrically, each edge outside the spanning tree closes a cycle. Starting at the root, we follow the tree path to \(i\), traverse the additional edge to \(k\), and return along the tree path from \(k\) to the root. The resulting permutation must fix the starting coordinate \(t\).
The pairing equations are solvable precisely when these products have a common fixed coordinate in each connected component. Indeed, any solution yields such a root coordinate, and conversely the tree determines all coordinates and the remaining edges verify every pairing equation. For a connected pattern there are $3w/2$ edges and $w-1$ tree edges, leaving $w/2+1$ fixed-point conditions. Individual fixed points of the products are not enough. They must agree on the root coordinate.

\subsection{Affine permutation blocks}
When $P_{r,j}$ is induced by $y\mapsto a_{r,j}y+b_{r,j}$, with $a_{r,j}$ a unit, \eqref{eq:pair-matrix} becomes the system
\begin{equation}\label{eq:pair-system}
\begin{gathered}
 a_{r,j_i}y_i+b_{r,j_i}\equiv
 a_{r,j_k}y_k+b_{r,j_k}\pmod N,\\
 r=0,1,2,\qquad \{i,k\}\in M_r.
\end{gathered}
\end{equation}
For $H_Z$, recall that its permutation blocks are
transposes of the permutation blocks of $H_X$.
Since $P^T=P^{-1}$ for a permutation matrix $P$,
if $P$ represents the affine permutation
$f(x)=ax+b$, then $P^T$ represents the permutation
\[
 f^{-1}(x)=a^{-1}(x-b)=a^{-1}x-a^{-1}b.
\]
Thus, for $H_Z$, the corresponding multiplier and
translation are $a^{-1}$ and $-a^{-1}b$, respectively.  Products and inverses of affine permutations are affine. Thus each tree path expresses $y_i$ as $A_it+B_i$, and each remaining edge $e$ gives a product in \eqref{eq:fixed-point} acting as $t\mapsto A_et+B_e$. Its fixed-point condition is
\begin{equation}\label{eq:path}
 (A_e-1)t\equiv-B_e\pmod N.
\end{equation}
For example, if the tree determines $y_2=at+b$ and $y_3=cy_2+d$, an additional edge requiring $y_3=et+f$ imposes $(ca-e)t\equiv f-cb-d\pmod N$. In particular, if $\gcd(A_e-1,N)$ does not divide $B_e$, the pattern is impossible. All remaining edge conditions must hold simultaneously, separately in each connected component.

\begin{theorem}[Modular pattern exclusion]\label{th:pattern}
Fix an even weight $w$, column block indices $j_1,\ldots,j_w\in\{0,\ldots,11\}$, and pair partitions $M_0,M_1,M_2$ of the position labels $\{1,\ldots,w\}$. Let $N=uv$ with $u,v>1$ and $\gcd(u,v)=1$. The system \eqref{eq:pair-system} has a solution $(y_1,\ldots,y_w)$ modulo $N$ if and only if it has a solution modulo both $u$ and $v$. More generally it is solvable modulo $N$ if and only if it is solvable modulo each prime power factor of $N$. Inconsistency modulo any divisor excludes the prescribed pattern at size $N$.
\end{theorem}
\begin{proof}
Reduction of a solution modulo $N$ gives solutions in the factors. Conversely, the CRT applied to each unknown coordinate combines the component solutions into a solution of every equation of \eqref{eq:pair-system}. Iterating gives the prime power statement.
\end{proof}

\begin{example}[Exclusion of a weight 22 pairing pattern]
\label{ex:weight22}
Let us return to C10, considered in Example~\ref{ex:modular-redesign}.
Consider a word in $\Ker H_Z(768)\setminus\im H_X(768)$.
Its nonzero positions $(j_i,y_i)$, in order from $i=1$
to $i=22$, are
\[
\begin{aligned}
 &(0,14),(0,593),(1,140),(1,233),(2,191),(2,575),\\
 &(2,578),(3,101),(3,107),(3,284),(3,545),(3,668),\\
 &(4,149),(4,446),(4,533),(5,47),(5,104),(5,488),\\
 &(5,515),(6,520),(9,318),(11,166).
\end{aligned}
\]
Each check meeting the support of this word meets
exactly two of its positions. Thus, the three pairings
$M_0,M_1,M_2$ are uniquely determined.

For example, consider positions 13 and 21, \emph{i.e.},
\[
 (j_{13},y_{13})=(4,149),\quad
 (j_{21},y_{21})=(9,318).
\]
In block row 1, the corresponding blocks of $H_Z(768)$
are $G_3^T$ and $F_4^T$, respectively. From
Table~\ref{tab:affine768}, we have
\[
 g_3(x)=307x+579,\quad f_4(x)=721x+760
\]
modulo 768. Therefore,
\begin{align*}
 g_3^{-1}(y_{13})
 &=307^{-1}(149-579)=614,\\
 f_4^{-1}(y_{21})
 &=721^{-1}(318-760)=614.
\end{align*}
Thus, positions 13 and 21 meet the same check in
block row 1, and hence $\{13,21\}\in M_1$.

We now ask whether this pairing pattern survives the change of translations in Example~\ref{ex:modular-redesign}. We keep $N=768$, the column block indices $j_i$ and the three pairings $M_0,M_1,M_2$, and write $\beta_i=b_i\bmod3$. The coefficients modulo 256 are unchanged, so the original coordinates still solve the pairing equations modulo 256. Since $768=256\cdot3$ and $\gcd(256,3)=1$, Theorem~\ref{th:pattern} reduces the solvability test to the equations modulo 3. We now work over $\F_3$. Modulo 3, the multipliers of $F_0,\ldots,F_5$ are $(2,2,1,2,1,1)$ and every $G_j$ is the identity, as we show in Section~\ref{sec:fixed}. Thus the first six block columns of $H_Z$ consist of identities modulo 3. Positions 1 through 19 lie in these block columns, and the pairing edges among them connect all of them, so their within block coordinates have a common residue $x$. The remaining positions 20, 21 and 22 lie in column blocks 6, 9 and 11.

The pairs $\{2,20\}$ and $\{12,20\}$, in block rows 1 and 2, give $y_{20}=f_1(x)=f_2(x)$. Similarly, $\{15,22\}$ in row 1 and $\{19,22\}$ in row 0 give $y_{22}=f_2(x)=f_1(x)$, and $\{13,21\}$ in row 1 gives $y_{21}=f_4(x)$. Hence
\[
 x=\beta_2-\beta_1,\quad
 y_{20}=y_{22}=x+\beta_2,\quad y_{21}=x+\beta_4.
\]
The two remaining pairs, $\{20,21\}$ in row 0 and $\{21,22\}$ in row 2, require
\begin{align*}
 f_0^{-1}(y_{20})&=f_3^{-1}(y_{21}),\\
 f_5^{-1}(y_{21})&=f_3^{-1}(y_{22}).
\end{align*}
Substitution gives the two conditions
\begin{align*}
 \beta_0-\beta_2-\beta_3+\beta_4&=0,\\
 \beta_1-\beta_3+\beta_4-\beta_5&=0.
\end{align*}
The translation residues of C10, $\boldsymbol\beta=(2,0,2,1,1,0)$, satisfy both. For B and D, which have $\boldsymbol\beta=(0,1,0,0,1,2)$ and $(0,1,0,0,2,1)$ (see Section~\ref{sec:fixed}), the left sides are $(1,0)$ and $(2,2)$, respectively. By Theorem~\ref{th:pattern}, neither redesign contains a word with this pairing pattern. This argument excludes only the prescribed pairing pattern. Other weight 22 patterns must be considered separately. \hfill$\square$
\end{example}

\subsection{Choosing translations to exclude prescribed patterns} \label{sec:patterns}
We now return to the fixed length redesign of
Example~\ref{ex:modular-redesign}, where we start with
the matrices $F_i$ and $G_j$, $0\leq i,j\leq5$, of
C10, with
coefficients given in Table~\ref{tab:affine768}, induced by the maps
\[
 f_i(x)=a_ix+b_i,\qquad g_j(x)=c_jx+d_j,
\]
respectively, with $a_i,c_j$ units modulo $N$.
The congruences
\begin{align}\label{eq:crt-commuting1}
 (a_i-1)d_j\equiv(c_j-1)b_i\pmod N
\end{align}
for all $i,j$ such that $i+j\not\equiv3\pmod6$
ensure that $F_iG_j=G_jF_i$ for the 30 required
pairs and, therefore, that $H_XH_Z^T=0$.

Let $p$ be a prime divisor of $N$. Recall that we
retain the multipliers $a_i,c_j$ of the original
affine permutations and allow $m$, $1\leq m\leq12$,
of the twelve translations $b_0,\ldots,b_5$ and
$d_0,\ldots,d_5$ to vary modulo $p$, keeping the
remaining $12-m$ translations fixed. This is a design
choice, not a restriction of the general pairing method.

With the multipliers fixed, the sufficient CSS
conditions \eqref{eq:crt-commuting1} are linear
in the translation parameters. This holds for $H_Z$ as well, since the translation
$-a^{-1}b$ of an inverse affine permutation is
linear in $b$ when $a$ is fixed. Recall that $P_{r,j}$ denotes the $(r,j)$ permutation block of either check matrix
induced by the affine map
\[
 y\mapsto a_{r,j}y+b_{r,j},
\]
where $r\in\{0,1,2\}$ and $j\in\{0,\ldots,11\}$.
For $H_X$,
\[
 (a_{r,j},b_{r,j})\in
 \{(a_i,b_i),(c_i,d_i)\mid 0\leq i\leq5\},
\]
while for $H_Z$,
\[
\begin{aligned}
 (a_{r,j},b_{r,j})\in\{&
 (a_i^{-1},-a_i^{-1}b_i),\\
 &(c_i^{-1},-c_i^{-1}d_i)
 \mid 0\leq i\leq5\}.
\end{aligned}
\]
Thus the pairing equations \eqref{eq:pair-system},
reduced modulo $p$,
\begin{align*}
 a_{r,j_i}y_i+b_{r,j_i}
 &\equiv a_{r,j_k}y_k+b_{r,j_k}\pmod p,\\
 &\qquad r=0,1,2,\quad \{i,k\}\in M_r,
\end{align*}
are also linear in both the unknown coordinates and
the translation parameters.
Let
\[
 \boldsymbol\beta=(\beta_0,\ldots,\beta_{m-1})
 \in\F_p^m
\]
denote the residues modulo $p$ of the $m$ selected
translations. Let
\[
 \mathcal T\defeq
 \left\{\boldsymbol\beta\in\F_p^m\mid
 \text{\eqref{eq:crt-commuting1} holds modulo }p
 \right\},
\]
where the remaining $12-m$ translations are fixed
at their prescribed values. We call the elements
of $\mathcal T$ {\em admissible} translation vectors.
Since the multipliers are fixed, these conditions
are linear in the translation parameters. Thus,
provided it is nonempty, $\mathcal T$ is an affine
subspace of $\F_p^m$.

For example, in Example~\ref{ex:modular-redesign},
$p=3$ and $m=6$. We allow the six translations
$b_0,\ldots,b_5$ to vary modulo 3. As we will show
in Section~\ref{sec:fixed}, the sufficient CSS
conditions force $d_j\equiv0\pmod3$ for all $j$.
Since $c_j\equiv1\pmod3$ for all $j$, the congruences
\eqref{eq:crt-commuting1} reduce to
\[
 (a_i-1)\cdot0\equiv(1-1)b_i\pmod3,
\]
which are satisfied for every choice of $b_i$.
Consequently, every $\boldsymbol\beta\in\F_3^6$
is admissible, and
\[
 \mathcal T=\F_3^6.
\]

Since every column of $H$ has odd weight, every
word in $\Ker H$ has even weight $w$. Fix an even positive integer $w$ and consider a
prescribed labelled pairing pattern
\[
 \Gamma=(j_1,\ldots,j_w;M_0,M_1,M_2)
\]
of a word of weight $w$. Recall that each $M_r$
partitions the $w$ positions into $w/2$ pairs.
Collecting the resulting $3w/2$ pairing equations
\eqref{eq:pair-system} over $\F_p$ yields
\begin{equation}\label{eq:linear-pattern}
 \mathbf y A_\Gamma
 =\boldsymbol\beta B_\Gamma+\mathbf c_\Gamma,
\end{equation}
where $\mathbf y=(y_1,\ldots,y_w)$,
$A_\Gamma\in\F_p^{w\times 3w/2}$ and
$B_\Gamma\in\F_p^{m\times 3w/2}$ are the coefficient
matrices of the unknown coordinates and the selected
translation parameters, respectively, and
$\mathbf c_\Gamma\in\F_p^{3w/2}$ accounts for the
fixed translations. Each column of $A_\Gamma$ and
the corresponding column of $B_\Gamma$ arise from
one pairing equation
\[
 a_{r,j_i}y_i-a_{r,j_k}y_k
 =b_{r,j_k}-b_{r,j_i}.
\]
We are interested in determining for which admissible
translation vectors $\boldsymbol\beta\in\mathcal T$
there exists a vector $\mathbf y\in\F_p^w$ satisfying
\eqref{eq:linear-pattern}. Let
\[
 V_\Gamma\defeq
 \left\{\boldsymbol\beta\in\mathcal T\mid
 \exists\,\mathbf y\in\F_p^w:
 \mathbf y A_\Gamma
 =\boldsymbol\beta B_\Gamma+\mathbf c_\Gamma
 \right\}.
\]
Let the rows of $K_\Gamma$ form a basis of
$\Ker A_\Gamma$. Since
\[
 \im A_\Gamma=(\Ker A_\Gamma)^\perp,
\]
we have
\begin{align*}
 &\boldsymbol\beta\in V_\Gamma\\
 &\iff \boldsymbol\beta\in\mathcal T
 \text{ and }
 \boldsymbol\beta B_\Gamma+\mathbf c_\Gamma
 \in\im A_\Gamma\\
 &\iff \boldsymbol\beta\in\mathcal T
 \text{ and }
 (\boldsymbol\beta B_\Gamma+\mathbf c_\Gamma)
 K_\Gamma^T=0.
\end{align*}
Therefore,
\begin{equation}\label{eq:bad-space}
 V_\Gamma=
 \{\boldsymbol\beta\in\mathcal T\mid
 (\boldsymbol\beta B_\Gamma+\mathbf c_\Gamma)
 K_\Gamma^T=0\}.
\end{equation}
Since these are linear equations in
$\boldsymbol\beta$, the set $V_\Gamma$ is either
empty or an affine subspace of $\mathcal T$.
Consequently, choosing
$\boldsymbol\beta\in\mathcal T\setminus V_\Gamma$
ensures that the pairing equations have no solution
modulo $p$ and hence, by Theorem~\ref{th:pattern},
no solution modulo $N$.

For example, the equations $y_2-y_1=\beta_1$ and $y_2-y_1=\beta_2$ require $\beta_1=\beta_2$. Choosing unequal translations excludes that pattern. The general design principle is to choose translations outside the union of the subspaces associated with undesirable patterns.

\begin{proposition}[Avoidance of configuration subspaces]\label{prop:avoidance}
For a finite collection $\mathcal P$ of prescribed patterns, every coefficient vector in
\[
 \mathcal T\setminus\bigcup_{\Gamma\in\mathcal P}V_\Gamma
\]
excludes all these patterns. In particular, such a choice exists if $\sum_{\Gamma\in\mathcal P}|V_\Gamma|<|\mathcal T|$. If $\mathcal T$ is a vector space and each $V_\Gamma$
is a proper vector subspace of $\mathcal T$, then
such a choice also exists whenever
$|\mathcal P|\leq p$.\end{proposition}
\begin{proof}
If $\boldsymbol\beta\notin V_\Gamma$, then by \eqref{eq:bad-space} the pairing equations have no solution modulo $p$. Since $p\mid N$, Theorem~\ref{th:pattern} excludes $\Gamma$ modulo $N$. Moreover, the union contains at most $\sum_{\Gamma\in\mathcal P}|V_\Gamma|$ points, so the stated inequality leaves at least one choice in $\mathcal T$ outside the union.

If $\mathcal T$ and all the $V_\Gamma$ are vector spaces, we can also use the fact that they contain zero. Let $h=\dim\mathcal T$. For $h\ge1$, each proper vector subspace contains at most $p^{h-1}$ points. Counting zero only once, at most $p$ such subspaces cover at most $1+p(p^{h-1}-1)<p^h$ points. For $h=0$ there are no proper vector  subspaces.
\end{proof}

The size condition in Proposition~\ref{prop:avoidance}
is sufficient but not necessary, since the subspaces
$V_\Gamma$ may overlap. In the census in the Appendix, even on one side the ten maximal subspaces have total size $243+5\cdot81+4\cdot27=756$, whereas there are only $729$ assignments. Counting their union exactly leaves $729-513=216$ choices on that side.

Proposition~\ref{prop:avoidance} selects residues modulo $p$. To construct coefficients modulo $N=p^e M$, with $p\nmid M$, these residues must lift to a solution of the required commutation congruences modulo $p^e$ and be combined with a compatible solution modulo $M$. For $e>1$ this lifting step is essential. For example, both residues solve $2d=0$ modulo 2, but only the even residue lifts to a solution modulo 4. In Section~\ref{sec:fixed}, $p=3$ occurs only once in $768=3\cdot256$, and the coefficients modulo 256 are fixed.

We emphasize that the existence of a solution of
\eqref{eq:pair-system} modulo $N$ does not necessarily
imply the existence of a nontrivial logical operator
of weight $w$. Indeed, we must first verify that
\[
 (j_i,y_i)\neq(j_k,y_k)
 \quad\text{for all }1\leq i<k\leq w.
\]
Equivalently, whenever $j_i=j_k$, we must have
\[
 y_i\not\equiv y_k\pmod N.
\]
Notice that this does not preclude
$y_i\equiv y_k\pmod p$ for a prime divisor $p$ of $N$.

If the $w$ positions are distinct, let
$v\in\F_2^{12N}$ be the word with support
\[
 \operatorname{supp}(v)
 =\{(j_i,y_i)\mid i=1,\ldots,w\}.
\]
By construction, $\wt(v)=w$ and $v\in\Ker H(N)$.
To determine whether $v$ represents a nontrivial
logical operator, we must also verify that
\begin{align*}
 v&\notin\im H_Z(N) \quad\text{if } H=H_X,\\
 v&\notin\im H_X(N) \quad\text{if } H=H_Z.
\end{align*}

Thus, to determine all nontrivial logical operators
of weight $w$ through their representatives, we must
consider all possible labelled pairing patterns
$\Gamma$ of weight $w$ and perform the above tests
for every solution of \eqref{eq:pair-system}.
However, to exclude a prescribed pattern $\Gamma$,
it suffices to show that \eqref{eq:pair-system}
has no solution modulo a divisor of $N$.

For example, the first two nonzero positions of
the word in Example~\ref{ex:weight22} are $(0,14)$
and $(0,593)$. Although
\[
 14\equiv593\equiv2\pmod3,
\]
the two positions are distinct modulo 768.
\section{A fixed length affine redesign}\label{sec:fixed}
We now apply the two screening methods to the fixed length redesign of the $[[9216,4612,22]]$ code considered in Example~\ref{ex:modular-redesign} and Section~\ref{sec:patterns}. Since $N=768=256\cdot3$, Proposition~\ref{prop:crt} allows us to work separately modulo 256 and modulo 3. We retain all original coefficients modulo 256 and all multipliers modulo 3, allowing only the translations modulo 3 to vary. We first determine which translations preserve CSS orthogonality by the sufficient commutation conditions, and then screen these choices for low weight configurations.

Modulo 3, the multipliers of $F_0,\ldots,F_5$ are $(2,2,1,2,1,1)$ and those of $G_0,\ldots,G_5$ are all 1. For each $G_j$, at least one $F_i$ with multiplier 2 satisfies $i+j\not\equiv3\pmod6$. Equation~\eqref{eq:crt-commuting} for this pair gives $(2-1)d_j\equiv0\pmod3$, hence $d_j\equiv0\pmod3$. Thus all $G_j$ reduce modulo 3 to identities. Every required pair $i,j$ such that $i+j\not\equiv3\pmod6$ now commutes for any choice of the six $F$ translations $\boldsymbol\beta=(\beta_0,\ldots,\beta_5)$ modulo 3. The admissible translation space is therefore $\mathcal T=\F_3^6$, and CRT recombination gives $\boxed{3^6=729}$ assignments within this fixed multiplier design. For C9 the roles reverse. Its $F_i$ have multiplier one and translation zero modulo 3~\cite{KasaiWitness}, so the six $G$ translations can be varied in the same way.

Let $\bar b_i$ denote the least nonnegative residue of the original $b_i$ modulo 256. Since $256\equiv1\pmod3$, the translation corresponding to $\beta_i$ is
\begin{equation}\label{eq:restore768}
 b_i=\bar b_i+256\bigl((\beta_i-\bar b_i)\bmod3\bigr).
\end{equation}
For example, $626\equiv114\pmod{256}$, and choosing $\beta_0=0$ gives $b_0=114$ in both redesigns.

The two choices of $\boldsymbol\beta$ giving the coefficients in Table~\ref{tab:affine768} are $(0,1,0,0,1,2)$ for B and $(0,1,0,0,2,1)$ for D. Recall that the matrix $P$ of $x\mapsto ax+b$ is specified by $e_xP^T=e_{ax+b}$.

We describe how we arrived at B and D. The 729 assignments fall into 41 classes under coordinate relabeling. Of these assignments, 144 give girth~8 and form eight classes. In six of the eight we can exhibit a logical operator of weight 24 by repetition. Thus only two classes require a full distance search if our aim is to improve on C9.

\subsection{Which choices preserve girth~8?}
We first determine which of the 729 assignments give girth~8. This allows us to describe the selection of B and D without requiring a previously computed list of low weight configurations.

Let $h_{r,j}$ be the permutation represented by block $P_{r,j}$ of either check matrix. Taking the subscripts of $f$ and $g$ modulo six, we have 
\[
h_{r,j}=
\begin{cases}
f_{j-r},&0\le j\le5,\\
g_{j-r},&6\le j\le11,
\end{cases}
\qquad\text{for }H_X,
\]
and
\[
h_{r,j}=
\begin{cases}
g_{r-j}^{-1},&0\le j\le5,\\
f_{r-j}^{-1},&6\le j\le11,
\end{cases}
\qquad\text{for }H_Z,
\]
with 
\[
f_i^{-1}(x)=a_i^{-1}(x-b_i),\qquad
g_i^{-1}(x)=c_i^{-1}(x-d_i).
\]
Passing from check block $r$ to check block $r'$ through column block $j$ takes the check index $x$ to $h_{r',j}h_{r,j}^{-1}(x)$. Following a closed walk in the block array gives an affine permutation $x\mapsto ax+b$. The walk closes at the original check precisely when $(a-1)x\equiv-b\pmod N$, which has a solution if and only if $\gcd(a-1,N)$ divides $b$.

For a cycle of length four or six, the block rows visited are distinct, as are the block columns, since consecutive labels of either type must differ, including the last and first. Up to rotation and reversal there are $\binom32\binom{12}2=198$ rectangles and $12\cdot11\cdot10$ ordered column triples for the row order $(0,1,2)$. On each side, no rectangle and only eight triples give a fixed point modulo 256. Modulo 3 the latter eight products are translations by four differences, up to sign. For example, the column triple $(0,2,1)$ in $H_X$ gives the identity modulo 256 and the translation $x\mapsto x+\beta_0-\beta_1$ modulo 3. Thus this triple gives a six-cycle exactly when $\beta_0=\beta_1$. Testing all eight triples on each side shows that both Tanner graphs have girth at least~8 if and only if
\begin{equation}\label{eq:girth768}
 \beta_0\ne\beta_1,\quad \beta_1\ne\beta_3,\quad
 \beta_2\ne\beta_4,\quad \beta_4\ne\beta_5.
\end{equation}
An eight-cycle always exists. Going from row 0 to row 1 and back through columns $(6,11)$ of $H_X$ or $(1,2)$ of $H_Z$ gives $x\mapsto511x+501$ modulo 768. This permutation has no fixed point and its square is the identity. The second traversal therefore closes the cycle.

There are three choices for $\beta_1$ and two choices each for $\beta_0$ and $\beta_3$. Similarly, there are three choices for $\beta_4$ and two each for $\beta_2$ and $\beta_5$. Hence $\boxed{(3\cdot2^2)^2=144}$ assignments give girth~8.

\subsection{Coordinate relabelings}

Some of the 729 assignments give equivalent quantum codes.
Indeed, a simultaneous permutation of the columns of $H_X$
and $H_Z$, together with independent permutations of their
rows, preserves both the quantum code parameters and the
girth of the Tanner graphs. We would therefore like to
identify assignments that are equivalent under such
coordinate relabelings, so that we need only examine one
representative from each resulting class.

Since we vary only the translations modulo 3, we consider
relabelings within each block that leave the coordinates
modulo 256 unchanged and act on the coordinates modulo 3
independently of their residues modulo 256. To determine
which relabelings preserve our construction, recall that
\[
 H_X=E[F\ \ G],\qquad H_Z=E[G^T\ \ F^T],
\]
and that all the $G_j$ are identities modulo 3.

Consider first the $3\times6$ block submatrix $EG$
of $H_X$. Since all its permutation blocks are identities
modulo 3, preserving these identities requires that we
apply the same relabeling, say $\phi_G$, to each of its
six block columns and each of its three block rows.
Similarly, considering the $3\times6$ block submatrix
$EG^T$ of $H_Z$, we obtain a second relabeling,
say $\phi_F$, common to all its block columns and
block rows.

Since the column permutations must be the same for
both check matrices, we thus apply $\phi_F$ to block
columns $0,\ldots,5$ and $\phi_G$ to block columns
$6,\ldots,11$ of both $H_X$ and $H_Z$.

Since every permutation of $\F_3$ is affine, we may write
\[
 \phi_F(x)=u_Fx+t_F,\qquad
 \phi_G(x)=u_Gx+t_G,
\]
where $u_F,u_G\in\F_3^*$ and $t_F,t_G\in\F_3$.

Under these relabelings, each affine permutation
$f_i(x)=a_ix+\beta_i$ in $H_X$ becomes
\begin{align*}
 &(\phi_G\circ f_i\circ\phi_F^{-1})(x)\\
 &\quad=u_G\bigl(a_iu_F^{-1}(x-t_F)+\beta_i\bigr)+t_G.
\end{align*}
Since we wish to retain the original multipliers $a_i$,
we must have $u_Gu_F^{-1}=1$, and hence
$u_F=u_G=u$. Thus
\[
 (\phi_G\circ f_i\circ\phi_F^{-1})(x)
 =a_ix+u\beta_i+t_G-a_it_F.
\]
The new translations are therefore
\[
 \beta_i'=u\beta_i+t_G-a_it_F.
\]
The corresponding permutations in $H_Z$ transform as
\[
 \phi_F\circ f_i^{-1}\circ\phi_G^{-1}
 =(\phi_G\circ f_i\circ\phi_F^{-1})^{-1},
\]
so that the required relationship between the two
check matrices is preserved.

The $2\cdot3\cdot3=18$ choices of $(u,t_F,t_G)$
define a group of coordinate relabelings acting on
$\mathcal T=\F_3^6$. We consider two assignments
equivalent if one can be obtained from the other by
one of these relabelings. To count the resulting equivalence classes, observe that for $u=1$ the translations add an arbitrary vector in $W=\operatorname{span}_{\F_3}\{(1,1,1,1,1,1),(2,2,1,2,1,1)\}$. These two vectors are linearly independent, so $\mathcal T/W$ has $3^4=81$ elements. The choice $u=-1$ pairs each nonzero coset with its negative and fixes the zero coset. Thus the 729 assignments form $1+(81-1)/2=41$ equivalence classes.

We now wish to choose a convenient representative from
each equivalence class of the 144 assignments giving girth
8, \emph{i.e.}, satisfying \eqref{eq:girth768}.
Since we have three parameters $u,t_F,t_G$ at our disposal,
we seek to prescribe three entries of $\boldsymbol\beta'$
in such a way that the resulting system has a unique
solution for $u,t_F,t_G$, regardless of the original
assignment $\boldsymbol\beta$ satisfying \eqref{eq:girth768}.

To this end, recall that the multipliers of
$F_0,\ldots,F_5$ modulo 3 are $(2,2,1,2,1,1)$.
We first choose two indices with equal multipliers
and whose corresponding translations are guaranteed
to be distinct by \eqref{eq:girth768}.
For example, since $a_0=a_1=2$ and $\beta_0\ne\beta_1$,
we have
\[
 \beta_1'-\beta_0'=u(\beta_1-\beta_0)\in\{-1,1\}.
\]
We may therefore normalize this difference to 1
by choosing $u=(\beta_1-\beta_0)^{-1}$.
Choosing $-1$ as the normalized difference would simply
give a different representative of the same
equivalence class.

We still have the freedom to choose $t_F$ and $t_G$.
To obtain a system with a unique solution for these two
parameters, we choose two indices with distinct multipliers.
Since $a_0=2$ and $a_2=1$, we may, for example, normalize
$\beta_0'$ and $\beta_2'$ to zero. Indeed, the conditions
$\beta_0'=\beta_2'=0$ give the system
\[
\begin{aligned}
 u\beta_0+t_G-2t_F&=0,\\
 u\beta_2+t_G-t_F&=0,
\end{aligned}
\]
which has the unique solution
\[
 t_F=u(\beta_0-\beta_2),\qquad
 t_G=u(\beta_0-2\beta_2).
\]
Since $\beta_1'-\beta_0'=1$, we also obtain
$\beta_1'=1$.

Thus every one of the 144 assignments giving girth
8 can be transformed, in exactly one way, into
an assignment of the form
\[
 \boldsymbol\beta'=(0,1,0,r,s,t).
\]
Substituting into \eqref{eq:girth768}, we obtain
\[
 1\ne r,\qquad 0\ne s,\qquad s\ne t,
\]
and hence
\[
 r\in\{0,2\},\qquad s\in\{1,-1\},\qquad
 t\in\{0,-s\}.
\]
There are therefore $2\cdot2\cdot2=8$ possible
representatives. Since the normalizing parameters
$u,t_F,t_G$ are uniquely determined, each equivalence
class contains exactly one such representative.
Thus the 144 assignments giving girth~8 fall into
eight equivalence classes of size 18.

Here $r,s,t$ denote translation residues. We abbreviate
each representative by its six digits. For example,
C10 has translation residues
$\boldsymbol\beta=(2,0,2,1,1,0)$ modulo 3.
Taking $u=1$, $t_F=0$ and $t_G=1$ gives the
representative $010221$.
For the normalized representatives $(0,1,0,r,s,t)$, the two conditions of Example~\ref{ex:weight22} reduce to $s=r$ and $t=1$. Of the eight representatives, only $010221$ satisfies both. Excluding this pairing pattern therefore removes C10 but leaves seven candidates, and we use the repetition test to narrow these to B and D.
\subsection{Selecting B and D by twofold repetition}
We now apply Theorem~\ref{th:twofold} to the eight
representatives obtained above, with $N=768$ and
$q=N/2=384$. For all eight representatives, binary
elimination gives
\[
\begin{aligned}
 r_X(q)&=r_Z(q)=3q-2,\\
 r_X(N)&=r_Z(N)=3N-2.
\end{aligned}
\]
Consequently, $k(q)=n_q-r_X(q)-r_Z(q)=6q+4=2308$ and $k(N)=n-r_X(N)-r_Z(N)=6N+4=4612$. By Theorem~\ref{th:twofold}, and since $r_Z(q)-r_X(q)=0$, 
\[
\begin{aligned}&\dim L_Z^{(2)}=\dim L_X^{(2)}=n_q-r_Z(N)=12q-(3N-2)\\&\quad\quad=384\cdot 12-(3\cdot 768-2)=2306.\end{aligned}
\]
We can now see the difference between the two kernels in Theorem~\ref{th:repetition}. On the $Z$ side, $r_X(384)=r_Z(384)=1150$. Hence
\begin{align*}
 \dim\Ker\widetilde{\rho}_Z
 &=\dim\Ker H_X(384)-\dim L_Z^{(2)}\\
 &=(12\cdot384-1150)-2306=1152,\\
 \dim\Ker\overline{\rho}_Z
 &=\dim\Ker\widetilde{\rho}_Z-r_Z(384)\\
 &=1152-1150=2.
\end{align*}
Equivalently, $k(384)-\dim L_Z^{(2)}=2308-2306=2$. The same calculation holds on the $X$ side. Thus on each side two independent nontrivial logical classes of the reduced code become trivial upon repetition.

\begin{table*}[!t]
\centering\small
\caption{Six normalized assignments with a weight 24 repeated logical. Each row gives a support at $q=384$ in $\Ker H(384)$.
The last column gives the consistency conditions modulo 3 for its matchings at $\boldsymbol\beta=(0,1,0,r,s,t)$.}\label{tab:supports}
\setlength{\tabcolsep}{5pt}
\begin{tabular}{ccll}
\toprule
$\boldsymbol\beta$ & $H$ & Support indices $384j+y$, starting at zero & Conditions in $\F_3$\\\midrule
$010220$ & $H_Z$ & $385,628,811,970,3131,3188,3329,3386,3987,4089,4092,4194$ & $-r+s-t=0$\\
$010212$ & $H_Z$ & $386,755,848,1061,3187,3202,3328,3445,3882,3885,3912,3915$ & $-r+s-t=0$\\
$010210$ & $H_X$ & $2,89,284,371,1563,1626,1761,1812,2380,2473,2803,2818$ & $-r-s+t=0$\\
$010221$ & $H_X$ & $1,244,271,358,1545,1644,1662,1911,2390,2591,2804,2945$ & $-r-s+t=0$\\
$010010$ & $H_Z$ & $771,963,1242,1434,1608,1800,2850,3042,3260,3452,3844,4036$ & $t=r,\ s=1-r$\\
$010020$ & $H_X$ & $5,197,387,579,1549,1741,2466,2658,3921,4113,4347,4539$ & $t=-r,\ s=r-1$\\
\bottomrule
\end{tabular}
\end{table*}

For each of six representatives, Table~\ref{tab:supports} gives a weight 12 word $u$ with $H(384)u^T=0$. Repeating $u$ twice within each column block and appending the resulting row to the opposite check matrix at size 768 increases its rank from 2302 to 2303. Each of these six codes thus has a nontrivial logical operator of weight 24 and can be discarded if we seek a distance larger than 24.

We illustrate how to obtain the first condition in the
last column of Table~\ref{tab:supports}. Our goal is to
determine for which choices of the translations modulo 3
the pairings of the positions in the first support remain
consistent.

Consider the representative $010220$ and the corresponding
weight 12 word in $\Ker H_Z(384)$. Writing each support
position as $384j+y$, we see that the support is contained
in column blocks $1,2,8$ and $10$, with two positions in
each of the first two blocks and four in each of the
remaining two.

Since the word belongs to $\Ker H_Z(384)$, each
parity-check equation involves an even number of positions
from its support. In this particular example, each
parity-check equation involving any of these positions
involves exactly two. Thus, in each block row, the twelve
positions are partitioned into six pairs.

Applying the permutation blocks of $H_Z(384)$, we find
that in both block rows 0 and 1 the four pairs
\[
\begin{aligned}
 &(3131,3987),\quad (3188,4092),\\
 &(3329,4089),\quad (3386,4194)
\end{aligned}
\]
each have one position in column block 8 and the other in
column block 10.
Recall that $H_Z=E[G^T\ \ F^T]$. The subarray of $H_Z$
corresponding to column blocks 8 and 10 is therefore
\[
\begin{array}{c|cc}
 &8&10\\ \hline
0&F_4^T&F_2^T\\
1&F_5^T&F_3^T\\
2&F_0^T&F_4^T
\end{array}
\]
Let $y,z$ denote the within block coordinates modulo 3
of the two positions in any one of these four pairs,
respectively. For the two positions to participate in
the same parity-check equation in each of block rows
0 and 1, we must have
\[
\begin{aligned}
 f_4^{-1}(y)&=f_2^{-1}(z),\\
 f_5^{-1}(y)&=f_3^{-1}(z).
\end{aligned}
\]
Since $a_4=a_2=a_5=1$ and $a_3=-1$ modulo 3,
these equations become
\[
\begin{aligned}
 y-z&=\beta_4-\beta_2,\\
 y+z&=\beta_5+\beta_3.
\end{aligned}
\]
This system has a unique solution over $\F_3$.
Consequently, all four positions in column block 8
have the same coordinate $y$ modulo 3, and all four
positions in column block 10 have the same coordinate
$z$ modulo 3.

In block row 2, the pairing is different. For example,
positions 3188 and 4194 now participate in the same
parity-check equation. Since their coordinates modulo 3
are again $y$ and $z$, respectively, we obtain
\[
 f_0^{-1}(y)=f_4^{-1}(z).
\]
Since $a_0=-1$ and $a_4=1$ modulo 3, this gives
\[
 \beta_0-y=z-\beta_4,
\]
or equivalently,
\[
 y+z=\beta_0+\beta_4.
\]
Comparing the two expressions for $y+z$, we obtain
\[
 \beta_0-\beta_3+\beta_4-\beta_5=0.
\]
For the normalized representatives
$\boldsymbol\beta=(0,1,0,r,s,t)$, this reduces to
\[
 -r+s-t=0.
\]

Eliminating the coordinate variables as in \eqref{eq:bad-space} gives the conditions in the table. The supports and rank tests establish nontriviality for the listed representatives.

The two remaining representatives are $010012$ and $010021$, corresponding to B and D, respectively. Neither satisfies any of the six systems in the last column. In fact, an exhaustive search at $q=384$ excludes nontrivial logical operators through weight 14 on both sides for each code. Since every column has odd weight, every kernel word has even weight. Thus $d_X(384),d_Z(384)\ge16$, and Theorem~\ref{th:repetition} gives
\[
 d_X^{(2)}\ge32,\qquad d_Z^{(2)}\ge32
\]
for both B and D. These bounds apply only to repeated representatives. As we will see, D has distance 24.

Our original search started with 65 pairing patterns. Excluding them left 432 assignments, of which 108 had girth~8 and formed six classes. Four of these admitted a weight 24 repetition, again leaving B and D. The argument above explains the selection directly from the eight classes with girth~8. The Appendix gives the full census at $q=384$ through weight 12, including all pairings at checks meeting four positions.

\subsection{The same redesign applied to C9}
For C9, the roles of $F$ and $G$ reverse. Modulo 3, the $F_i$ are identities and the multipliers of $G_0,\ldots,G_5$ are $(1,2,1,2,1,2)$~\cite{KasaiCatalogue}. We vary the six $G$ translations modulo 3, retaining their residues modulo 256 and keeping all other coefficients fixed. Applying the same tests for cycles of lengths four and six to the 729 assignments leaves 36 with girth~8. Under the relabelings above with $F$ and $G$ interchanged, these form two classes of size 18, one of which contains C9. Representatives of the two classes have $G$ translation residues $(0,0,1,1,2,2)$ and $(0,0,1,2,2,1)$ modulo 3. For these two representatives, the following weight 12 words at $q=384$, indexed by $384j+y$, lie in $\Ker H_X(384)$ and $\Ker H_Z(384)$, respectively,
\begin{align*}
\{&2304,2540,2808,2980,3084,3092,\\&3248,3368,3900,3956,3964,3972\},\\
\{&0,200,228,300,604,624,\\&788,1128,1624,1688,1808,1824\}.
\end{align*}
Their twofold repetitions have zero syndrome and increase the rank of the opposite check matrix at size 768 by one. Since coordinate relabelings preserve weight and stabilizer membership, every code in these two classes has a nontrivial logical operator of weight 24. Thus none of the 36 assignments preserving girth~8 improves on the distance of C9.

\subsection{Certified parameters}
Both selected codes have row weight~12, column weight~3, girth~8 and check ranks 2302 on both sides, giving $k=4612$. At full length we excluded nontrivial logical operators through weight 26 for B and weight 22 for D. Since every kernel word has even weight, the witnesses below give
\[
 \text{B}\colon\ [[9216,4612,28]],\quad
 \text{D}\colon\ [[9216,4612,24]].
\]
The different minimum distances prove that B and D are inequivalent under qubit permutations and global interchange of $X$ and $Z$. Table~\ref{tab:distance-certification} in the Appendix gives the full search coverage.

\subsection{Explicit logical witnesses}
For B, let $u_X\in\Ker H_Z(384)$ and $u_Z\in\Ker H_X(384)$ have the following supports in zero based coordinates $384j+y$.
\begin{align*}
 S_X=\{&944,965,1005,1032,1326,1479,1526,1535,\\
 &3462,3516,3567,3609,4241,4292,4334,4487\},\\
 S_Z=\{&0,117,156,345,1597,1633,1684,1720,\\
 &2435,2508,2546,2601,2816,2931,2933,2946\}.
\end{align*}
For D we take the following supports in the same order.
\begin{align*}
 S_X=\{&0,96,495,711,909,1005,1206,1422,\\
 &1587,1611,2130,2154,3459,3639,4303,4315\},\\
 S_Z=\{&0,117,156,345,1556,1592,1853,1889,\\
 &2508,2563,2601,2674,2931,2944,2946,3061\}.
\end{align*}
For each code and each $A\in\{X,Z\}$, let $v_A=\rho^{(12)}(u_A)$ with $q=384$ and $N=768$. Each $384j+y$ is replaced by $768j+y$ and $768j+y+384$. The resulting words have weight 32. Direct binary elimination gives
\[
 H_Z(N)v_X^T=H_X(N)v_Z^T=0,\qquad
 \rk\begin{bmatrix}H_A(N)\\v_A\end{bmatrix}=2303.
\]
Since $r_A(N)=2302$, all four repetitions are nontrivial. Together with the exclusions through weight 14 at $q=384$, Theorem~\ref{th:repetition} gives, for both B and D,
\[
 d_X(384)=d_Z(384)=16,\qquad d_X^{(2)}=d_Z^{(2)}=32.
\]

It remains to examine threefold repetitions. Here we need only one calculation, since C10, B and D agree modulo $q=256$. We searched through weight 14 using 96 starting coordinates for each check matrix. Every word found below weight 14 was a stabilizer. The following supports, indexed by $256j+y$, attain weight 14 on the two sides.
\begin{align*}
 S_X=\{&0,504,602,741,821,885,1046,1655,\\
       &1702,1705,2033,2270,2934,2983\},\\
 S_Z=\{&0,278,368,459,646,717,811,866,\\
       &912,1208,2267,2284,2399,2616\}.
\end{align*}
Each word has zero syndrome and increases the corresponding stabilizer rank from 766 to 767. Since three is odd, the repeated words remain nontrivial. Thus
\[
 d_X^{(3)}=d_Z^{(3)}=3\cdot14=42.
\]
The only prime divisors of 768 are 2 and 3. By the prime index argument in Section~\ref{sec:reduced}, the least weight of a nontrivial proper repetition is therefore $\min\{32,42\}=32$ on each side for both B and D.

For B, let $x$ and $z$ have the following supports in zero based physical coordinates.
\begin{align*}
 \mathcal S_x=\{&3,114,279,606,768,929,939,\\&1098,1269,1364,1389,1416,1563,1626,\\&1706,1739,1848,1863,2094,2109,4647,\\&4827,4890,5070,5396,5432,6077,6113\},\\
 \mathcal S_z=\{&5,449,870,882,996,1416,1750,\\&2146,3098,3278,4693,4768,5542,5601,\\&5839,5925,6220,6448,7326,7602,7995,\\&8079,8512,8520,8610,8652,8718,8836\}.
\end{align*}
Direct substitution gives $H_Zx^T=0$ and $H_Xz^T=0$. The two supports intersect only at coordinate 1416, so $xz^T=1$ over $\F_2$. Since every row of $H_X$ is orthogonal to $z$, we have $x\notin\row H_X$. Similarly, $z\notin\row H_Z$. Thus both words represent nontrivial logical operators of weight 28. Together with the exclusion through weight 26 and even parity, this proves
\[
 d_X(\mathrm B)=d_Z(\mathrm B)=d_Q(\mathrm B)=28.
\]

With zero based physical coordinate indices, a weight 24 word for D in $\Ker H_Z$ has support
\begin{align*}
\{&1,112,298,586,778,892,1411,1660,\\
&1909,2002,2389,2779,2950,2965,3310,3400,\\
&3592,3739,3871,3982,4009,5384,6896,8680\}.
\end{align*}
Appending this word to $H_X$ increases the rank from 2302 to 2303. Its weight is below 32, so it cannot arise by any proper repetition. Thus in both B and D the minimum distance is attained outside the class of proper repetitions.

The smaller reduction at $q=192$ gives another illustration. For B, the reduced kernel $\Ker H_X(192)$ contains a word whose support, indexed by column block and reduced coordinate, is
\begin{align*}
\{&(0,5),(1,107),(2,34),(2,43),(3,61),\\
 &(5,83),(5,122),(6,170),(7,166),(9,104)\}.
\end{align*}
Repeating at offsets $0,192,384,576$ gives a weight 40 word with zero $H_X$ syndrome. Appending it to $H_Z$ increases rank by one. This fourfold repetition is also a twofold repetition from size 384, although it does not attain the minimum repeated weight.

\section{Further selective orthogonality constructions}\label{sec:further}
The affine redesign is one use of the selective orthogonality principle. We now illustrate another source of noncommuting permutations and show how quotient screening explains differences between codes of the same length as well as codes of different lengths.

\subsection{A retained row criterion and group actions}
For a parent with $m$ block positions, form $F,G$ by replacing the six position shift by the $m$-position cyclic left shift. Then $FG+GF=\sum_{r=0}^{m-1}S^r\otimes\Psi_r$, where now $\Psi_r=\sum_{i=0}^{m-1}(F_iG_{r-i}+G_{r-i}F_i)$ with subscripts taken modulo $m$. Let $T$ be the common set of retained block rows, and let $E_T$ select them. The following observation explains which parent commutators can be left unconstrained. Yang, Duckering and Dua~\cite{GALA} allow the terms contributing to an active block to cancel in the aggregate. In our notation, the relevant blocks are indexed by the differences of retained rows.
\begin{proposition}
The arrays $E_T[F\ G]$ and $E_T[G^T\ F^T]$ satisfy CSS orthogonality if and only if $\Psi_r=0$ for all $r\in T-T$, where differences are taken modulo $m$. If $|T|>m/2$, full parent commutation is necessary.
\end{proposition}
\begin{proof}
The $(a,b)$ block of the retained part of $FG+GF$ is $\Psi_{b-a}$. If $|T|>m/2$, the sets $T$ and $T+r$ intersect for every $r$, so every residue is a difference.
\end{proof}
For $m=6$ and $T=\{0,1,2\}$, only $\Psi_3$ can remain nonzero. This motivates the following group based selection rule.
Let $\mathcal G$ be a finite group of order $N$, and let $L(a)$ and $R(b)$ denote the permutations $x\mapsto ax$ and $x\mapsto xb$ of its elements. They commute with each other, even if $\mathcal G$ is nonabelian. This commutation of left and right actions also underlies the two-block group algebra construction of Lin and Pryadko~\cite{LinPryadko}. Here we introduce an additional left factor in $G_3$ so that the only possible failure of cross commutation contributes to $\Psi_3$. Choose $a_0,\ldots,a_5,b_0,\ldots,b_5,c\in\mathcal G$ such that $a_ic=ca_i$ for $i=1,\ldots,5$, and set
\[
 F_i=L(a_i),\qquad G_j=\begin{cases}R(b_j),&j\ne3,\\ L(c)R(b_3),&j=3.\end{cases}
\]
All required cross pairs commute: only $(F_0,G_3)$ may fail to commute, with contribution
\[
 \Psi_3=(L(a_0c)+L(ca_0))R(b_3).
\]
Thus CSS orthogonality follows before constructing the binary matrices. Choosing $a_0c\ne ca_0$ allows $\Psi_3$ to be nonzero. Unlike circulant designs, the left actions need not commute among themselves, and neither need the right actions.

\subsection{A group construction of length 10800}
We now apply the preceding construction to the group
\[
 \mathcal G=D_5\times S_3\times\cZ_{15},
\]
where $D_5$ is the dihedral group of order ten,
consisting of the rotations and reflections of a regular
pentagon, $S_3$ is the symmetric group on three elements,
and $\cZ_{15}$ is the cyclic group of order 15 under
addition modulo 15. Thus
\[
 N=|\mathcal G|=10\cdot6\cdot15=900,
\]
giving a quantum code of length $n=12N=10800$. This example fits the direct product construction of~\cite{GALA} with $L=12$, $J=3$, $k=60$ and $m=15$ in their notation. The permutations act on the 60 elements of $D_5\times S_3$ and the shifts act on $\cZ_{15}$. Our choice of left and right actions confines the failure of commutation to $(F_0,G_3)$.

To read Table~\ref{tab:group}, let $r(x)=x+1$ and $s(x)=-x$ on $\cZ_5$, and write $t=(0\ 1\ 2)$ and $u=(0\ 1)$ in $S_3$. Products act from right to left. Index the elements of each group from zero in the following order,
\begin{align*}
 D_5&:\quad 1,r,s,r^2,r^4s,rs,r^3,r^3s,r^2s,r^4,\\
 S_3&:\quad 1,u,t,tu,t^2u,t^2.
\end{align*}
A triple $(i,j,k)$ specifies the elements at indices $i,j$ and the residue $k$ modulo 15. Its within block index is $90i+15j+k$.
\begin{table}[ht]
\centering\small
\begin{tabular}{@{}ccc@{}}
\toprule
$i$ & $a_i$ & $b_i$\\
\midrule
$0$ & $(7,5,2)$ & $(4,5,10)$\\
$1$ & $(6,0,12)$ & $(9,0,0)$\\
$2$ & $(1,0,4)$ & $(6,2,13)$\\
$3$ & $(7,0,14)$ & $(4,5,13)$\\
$4$ & $(3,0,8)$ & $(5,2,7)$\\
$5$ & $(9,0,2)$ & $(3,5,4)$\\
\midrule
\multicolumn{3}{c}{$c=(0,3,0)$}\\
\bottomrule
\end{tabular}\caption{Group elements for the $[[10800,5404,24]]$ code.}\label{tab:group}
\end{table}
The resulting matrices each have rank 2698, row weight~12, column weight~3 and girth~8. The archived exhaustive lower bound certificate and a weight 24 logical witness give $[[10800,5404,24]]$. In particular, the construction shows that selective orthogonality is not restricted to affine permutations on a cyclic coordinate set. A zero based support of the weight 24 $X$-logical is
\begin{align*}
\{&270,369,546,887,939,1202,1266,1436,\\
 &2106,2650,3582,3693,5031,5839,6743,6844,\\
 &7141,7594,7870,7931,8404,8919,9194,10525\}.
\end{align*}
It is in $\Ker H_Z$ and outside $\row H_X$.

\emph{Remark.} This construction also admits a trivariate
polynomial representation. Indeed, recall from
\eqref{eq:Kasai} that the parent matrices are polynomials
in the cyclic shift $S$ of order six. Since $\cZ_6\cong\cZ_2\times\cZ_3$, we may represent
$S$ by the product $xy$ of two independent cyclic shifts
of orders two and three, respectively.

Moreover, since $\mathcal G=D_5\times S_3\times\cZ_{15}$,
each of the $900\times900$ permutation blocks $F_i,G_j$
can be written as the Kronecker product of a
$60\times60$ permutation matrix acting on $D_5\times S_3$
and a cyclic shift on $\cZ_{15}$.
Denoting the latter
shift generator by $z$, we obtain a representation of
both parent matrices as $60\times60$ matrices with
entries in the quotient ring
\[
 \F_2[x,y,z]/(x^2-1,y^3-1,z^{15}-1).
\]
The three variables commute, since they correspond to
independent cyclic shifts, although their matrix
coefficients need not commute.

For the particular choice of group elements in
Table~\ref{tab:group}, we observe an additional
cancellation. The $\cZ_{15}$ components of $a_0$, $b_3$
and $c$ are $2$, $13$ and $0$, respectively. Thus the
only noncommuting cross pair, $(F_0,G_3)$, contributes a
cyclic shift of $z^{2+13}=1$. Moreover, since
$S^3$ corresponds to $(xy)^3=x$, the matrix
$FG+GF$ involves only the variable $x$.
This additional cancellation is not required for
CSS orthogonality.
\subsection{An affine comparison at the same length}
At $N=900$, we take the multiplier--translation pairs given, in order $i=0,\ldots,5$, by
\begin{align*}
(a_i,b_i):\;&(61,0),(1,216),(1,657),\\ & (61,3),(1,396),(1,657),\\
(c_i,d_i):\;&(101,0),(1,255),(1,855),\\ & (101,5),(1,150),(1,540).
\end{align*}
The resulting affine code has parameters $[[10800,5404,20]]$ with the same row and column weights and girth. We obtain weight 20 logical operators by repeating weight 10 quotient words at $q=450$. At the same length and dimension, the left--right code has distance 24. The code C10 of length 9216 has a minimum twofold logical weight of 24, although its full distance is 22. Thus reduction to smaller arrays is a useful screen, even when it does not characterize the whole distance.

\subsection{A larger affine construction}
We now consider another affine construction from Kasai's catalogue~\cite{KasaiCatalogue}, the main entry with seed $17613728482828666$, with $N=1536=2\cdot768$ and parameters $[[18432,9220,d_Q]]$, for which Kasai obtained $d_Q\leq48$. Its affine coefficients are given in Table~\ref{tab:affine1536}. Although the size of the permutation matrices has doubled, these coefficients do not, in general, reduce modulo 768 to those of C10. For example, the multiplier $a_0=1069$ reduces to $301$ modulo 768, whereas $a_0=557$ for C10.

\begin{table}[!t]\centering\small
\begin{tabular}{lrrrrrr}\toprule
$i$&0&1&2&3&4&5\\\midrule
$a_i$&1069&401&1361&433&641&209\\
$b_i$&1446&1160&1128&24&1088&40\\
$c_i$&1039&1501&319&97&97&985\\
$d_i$&111&318&711&1488&816&12\\\bottomrule
\end{tabular}\\~\caption{Affine coefficients of Kasai's main
construction modulo 1536~\cite{KasaiCatalogue}.}\label{tab:affine1536}\end{table}

 Both check matrices have rank 4606. The reduced arrays at sizes 768 and 384 are four-cycle-free, whereas both check matrices at $q=512$ have four-cycles. At $q=768$, an exhaustive search excludes nontrivial logical operators through weight 14 on both sides. Since kernel words have even weight, $d_X(768),d_Z(768)\ge16$ for this reduction. Thus Theorem~\ref{th:repetition} gives a lower bound of 32 on the weight of every nontrivial twofold repetition. An index three quotient search at $q=512$ excludes quotient logicals through weight 14. Even kernel weights therefore give $d_X(512),d_Z(512)\ge16$. Hence every threefold logical has weight at least 48. Since 2 and 3 are the only prime divisors of 1536, every nontrivial logical obtained by proper repetition has weight at least 32. 

The weight 22 pairing pattern of Example~\ref{ex:weight22} also cannot occur in this construction. We keep the column block indices and the three pairings, let $y_1=t$, and follow the edges $\{1,10\}$, $\{10,13\}$, $\{10,18\}$, $\{18,15\}$, $\{15,22\}$ and $\{22,21\}$ of the pairing graph, in block rows 2, 0, 1, 2, 1 and 2, respectively. With the coefficients in Table~\ref{tab:affine1536}, and all computations modulo 1536, the paths $1\to10\to13$ and $1\to10\to18\to15\to22\to21$ give
\begin{align*}
 y_{10}&=1255t+123, & y_{13}&=121t+1020,\\
 y_{18}&=121t+348, & y_{15}&=121t+1212,\\
 y_{22}&=1001t+660, & y_{21}&=1033t+1060.
\end{align*}
The edge $\{13,21\}$ in block row 1 requires $g_3^{-1}(y_{13})=f_4^{-1}(y_{21})$, that is, $y_{13}=1505y_{21}+1424=233t+820$. Comparing the two expressions for $y_{13}$ gives $112t\equiv200\pmod{1536}$. Reducing modulo 16 gives $0\equiv8\pmod{16}$, a contradiction. Hence by Theorem~\ref{th:pattern} the pattern cannot occur.

A useful upper bound construction comes from the omitted block $\Psi_3$. Let $u$ be zero outside parent block 3, with block vector $h=e_0+e_{384}+e_{768}+e_{1152}$. Direct substitution gives $\Psi_3h^T=0$. Hence $v=(uG^T,uF^T)$ satisfies $H_Xv^T=E(FG+GF)u^T=0$ and has weight 48. Appending $v$ as a row to $H_Z$ increases rank from 4606 to 4607. Complete exclusion through weight 26 yields $[[18432,9220,28\le d_Q\le48]]$.

Table~\ref{tab:maincodes} summarizes the parameters of
the codes considered in this paper. All seven codes have
column weight~3, row weight~12, and girth~8,
with rates slightly above one half.
\begin{table}[!t]\centering\small
\begin{tabular}{lrrl}\toprule
Construction&$n$&$k$&$d_Q$\\\midrule
B&9216&4612&28\\
D&9216&4612&24\\
Kasai C9~\cite{HZ}&9216&4612&24\\
Kasai C10&9216&4612&22\\
Affine (four noncirculant blocks)&10800&5404&20\\
Left--right group&10800&5404&24\\
Kasai affine&18432&9220&28--48\\\bottomrule
\end{tabular}\\~\caption{Principal constructions and reference codes. The distance of C9 is from~\cite{HZ}. Table~\ref{tab:distance-certification} gives the certificates for the other six codes. All have check degrees $(3,12)$ and girth~8.}\label{tab:maincodes}
\end{table}

\section{Decoding performance}\label{sec:decoding}
We compare the four codes of length 9216 under code-capacity depolarizing noise with perfect syndrome measurements. We use Kasai's joint BP implementation~\cite{KasaiDecoder} (revision \texttt{d005d9d}) with at most 1000 iterations, flip history 5 and no damping. The error probabilities are $1-p$ for the identity and $p/3$ for each of $X,Y,Z$. All codes use the same flip and reliability based postprocessing, without code specific elementary trapping set libraries, so that differences in the coverage of such libraries do not affect the comparison. A frame succeeds if its residual is a stabilizer.

To estimate the frame error rate (FER), we simulated between 4000 frames per code at $p\geq0.050$ and about $10^7$ frames per code at $p=0.040$. At $p\geq0.050$, all four codes were decoded on the same error realizations. Because the runs at small $p$ were examined in stages, we use a 95\% confidence sequence for each code and probability, which remains valid when the number of frames depends on the failures already observed. It is obtained by averaging the binomial likelihood ratio over a $\mathrm{Beta}(1/2,1/2)$ distribution and excluding every FER at which this average exceeds $1/0.05=20$. For a run of $n$ frames with no failures, the upper limit on the FER is therefore the value $\epsilon$ that satisfies
\[
\frac{1}{\pi}\int_0^1\frac{(1-q)^n}{(1-\epsilon)^n}\,\frac{dq}{\sqrt{q(1-q)}}=20,
\]
The solution is approximately $\ln(20\sqrt{\pi n})/n$. For the runs with no failures at $p=0.040$ and $0.042$, this gives upper limits of about $1.1\times10^{-6}$ and $1.4\times10^{-6}$, respectively.

\begin{figure}[!t]
\centering
\includegraphics[width=\columnwidth]{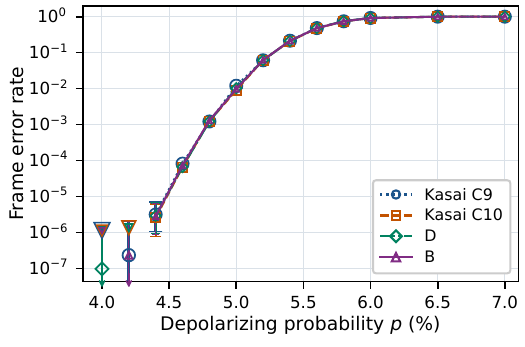}
\caption{Frame error rates under joint BP with common postprocessing. At $p=0.040$ and $0.042$, the markers of the four codes are plotted at the same value of $p$ and may overlap. Error bars at $p\leq0.044$ show 95\% confidence sequences. Arrows mark lower limits below the plotted range. Open downward triangles give the upper limits from the same confidence sequences for runs with no failures (C9, C10 and B at $p=0.040$; C10 and D at $p=0.042$).}
\label{fig:depolarizing}
\end{figure}

As Fig.~\ref{fig:depolarizing} shows, the four codes have very similar FERs in the waterfall region. At $p=0.040$ and $0.042$ we observed at most two failures per code, and at $p=0.044$ we observed 27, 22, 25 and 24 failures for C9, C10, D and B, respectively, corresponding to FERs between $2.57\times10^{-6}$ and $3.16\times10^{-6}$. All 103 failures at $p\leq0.044$ and all 1285 failures at $p=0.046$ and $p=0.048$ were due to decoder nonconvergence. In these runs, whenever the decoder returned an estimate with the measured syndrome, the residual was a stabilizer. These observations do not establish an error floor advantage for any of the four codes.

It is useful to compare these observations with the error correction guaranteed by the minimum distance. Let $t=\lfloor(d_Q-1)/2\rfloor$. Two errors of weight at most $t$ having the same syndrome differ, up to phase, by an operator of zero syndrome and weight at most $2t<d_Q$. Their difference must therefore be a stabilizer. Under ideal decoding, C10 corrects all errors of weight at most 10, C9 and D each correct all errors of weight at most 11, and B corrects all errors of weight at most 13. An iterative decoder need not attain these radii. It would be interesting to investigate how the larger minimum distances can be exploited in decoding, particularly in the error floor regime.

\section{Conclusion}\label{sec:conclusion}
In this paper, we showed that the minimum distance of sparse CSS codes built from affine permutations can be increased without changing the length, dimension, check weights or girth. Through the CRT, the translations modulo one factor of the lift size can be varied, subject to the commutation congruences, while CSS orthogonality is preserved. Logical operators of the smaller quotient codes that remain nontrivial upon repetition then bound the distance of the full code, which gives an inexpensive test for ruling out choices. Starting from C10, fixing the affine coefficients modulo 256 and varying six translations modulo 3 gave eight classes with girth~8, six of which have a weight 24 logical operator by repetition. For both remaining codes, B and D, the lightest nontrivial twofold and threefold repetitions have weights 32 and 42, respectively. The full-length searches give $d_X=d_Z=28$ for B and $d_Q=24$ for D. Thus B improves on C9 by four and on C10 by six, and the repetition test alone cannot distinguish B from D. For C9, varying the six $G$ translations modulo 3 while preserving girth~8 gives no improvement beyond distance 24. We also constructed a $[[10800,5404,24]]$ group code and showed that $28\leq d_Q\leq48$ for Kasai's code of length 18432. Under BP decoding, the four codes of length 9216 perform similarly.

\appendix[Distance certification]\label{sec:verification}
For completeness we summarize how we computed the lower bounds on the minimum distance. A minimum nontrivial logical support is inclusion-minimal among nonzero kernel supports: otherwise it splits into two smaller disjoint kernel supports, at least one of which is nontrivial modulo the opposite row space. Starting with a variable, choose an unsatisfied check and branch on each available neighbor that can be added. Any target inclusion-minimal support containing the current support must contain a neighbor of that check, so at least one branch follows the target. If the current syndrome is zero, test row space membership and stop that branch. Ordering available neighbors and excluding earlier neighbors in later branches avoids duplicate paths without losing targets. Verified automorphisms of both check matrices allow one root per coordinate orbit, with earlier orbits excluded. To see why excluding earlier orbits is safe, take the first orbit meeting a minimum logical support. A symmetry sends one of its support positions to the chosen root while preserving every orbit. The transformed support still avoids all earlier orbits. The archived affine searches use additional necessary parity based lower bounds on the remaining number of variables. In particular, if $U$ is the current set of unsatisfied checks, each additional variable can meet at most three of them, so at least $\lceil |U|/3\rceil$ additional variables are required. A lower bound exceeding the threshold is a valid pruning rule. All kernel weights are even since the columns have weight~3.

\subsection{Reducing the number of starting coordinates}
For the codes of length 9216 in Table~\ref{tab:affine768} and their reductions at sizes 256 and 384, the coordinate orbits can be described explicitly. Let $\ell=m/32$ for $m\in\{256,384,768\}$ and define
\[
 T_m(x)=x+\ell(2x+11)\pmod m.
\]
Each constituent map $x\mapsto ax+b$ in the table satisfies $2b\equiv11(a-1)\pmod{32}$. By \eqref{eq:crt-commuting} it commutes with $T_m$. Applying $T_m$ in every block therefore preserves both kernels and both row spaces.

To determine the orbit length, use the integer affine map $T(x)=(1+2\ell)x+11\ell$ and write $\Delta_j=T^{2^j}(x)-x$. Then $\Delta_0/\ell=2x+11$ is odd and
\[
 \Delta_{j+1}=\bigl(1+(1+2\ell)^{2^j}\bigr)\Delta_j.
\]
Since $\ell$ is even, the factor in parentheses is $2$ modulo 4. Thus $\Delta_j/\ell$ is $2^j$ times an odd integer. It follows that $T_m^{32}(x)=x$ and $T_m^{16}(x)\ne x$ for every $x$. Each orbit has size 32, so it suffices to take $12m/32$ starting coordinates on each side, giving 96 at size 256, 144 at size 384 and 288 at size 768.

For $N=1536$, the permutation $T(x)=49x+600$ commutes with every map $x\mapsto ax+b$ of Table~\ref{tab:affine1536}, since $48b\equiv600(a-1)\pmod{1536}$. Now $T(x)-x=24(2x+25)$, so the same doubling argument gives orbits of size 64. For the affine code of length 10800, translation by 45 commutes with every constituent map since $45(a-1)\equiv0\pmod{900}$ for each multiplier $a$. Its orbits have size 20.

For the group code, right multiplication by $(1,t^i,z)$, where $0\le i<3$ and $z\in\cZ_{15}$, commutes with all left actions. It also commutes with each $R(b_j)$ since the $S_3$ components of the $b_j$ are powers of $t$. This subgroup acts freely, giving $900/45=20$ orbits per block. These descriptions give the orbit partitions used in the searches.

\subsection{A lower bound on the number of additional coordinates}
For a partial support $S$ and an admissible completion $S\cup R$, let $t(v)$ be the number of neighbors of an available coordinate $v$ in the unsatisfied check set $U$. For a further bound, call an available coordinate external if $t(v)>0$, and internal otherwise. For an external $v$, let $B(v)$ be the satisfied checks incident to $v$ for which $v$ is the only available external neighbor. If $v\in R$, each $b\in B(v)$ must meet at least one internal coordinate of $R$, since its parity was even before the extension. Such checks are distinct across different external coordinates, by uniqueness of the external neighbor. Let $\lambda_b$ be the maximum number of satisfied checks with exactly one available external neighbor incident to any available internal coordinate meeting $b$. If there is no such internal neighbor, selecting $v$ is impossible. Otherwise an internal coordinate meeting $b$ can be assigned a charge $1/\lambda_b$ for that check. For a fixed internal coordinate $w$, its number $\lambda(w)$ of these incident checks is at most $\lambda_b$ at every charged check, so its total charge is at most one. Assigning one internal neighbor in $R$ to each required check proves
\[
 |R|\ \ge\sum_{v\in R:\,t(v)>0}\left(1+\sum_{b\in B(v)}\frac1{\lambda_b}\right).
\]
The weaker version uses $\lambda_b\le3$. Distribute the term for $v$ equally over its $t(v)$ unsatisfied checks. Every unsatisfied check has at least one external neighbor in the completion, hence
\[
 |R|\ge\sum_{c\in U}\min_{\substack{v\text{ available},\ v\sim c\\v\text{ feasible}}}
 \frac{1+\sum_{b\in B(v)}1/\lambda_b}{t(v)}.
\]
An empty minimum makes completion impossible. The implementation uses integer scaled lower bounds (rounding down individual contributions where necessary), then rounds the sum up to an integer. Adding $|S|$ and rounding to the next even weight is valid because every completed kernel support has even weight. A branch is removed only if the resulting lower bound exceeds the search threshold. This proves the pruning criteria for the described affine search. The independent output audits do not rerun every branch.

\subsection{Full length searches}
Table~\ref{tab:distance-certification} summarizes the searches at full length. The root counts apply separately to $H_X$ and $H_Z$. For each code, we excluded nontrivial logical operators through weight $W$ on both sides and found a nontrivial logical operator of weight $w$ on at least one side. Since every kernel word has even weight, we obtain $W+2\leq d_Q\leq w$.

\begin{table}[!ht]
\centering
\caption{Distance certification at full length. The orbit size is $h$, and $R=n/h$ is the number of roots per check matrix.}
\label{tab:distance-certification}
\footnotesize
\setlength{\tabcolsep}{3pt}
\begin{tabular*}{\columnwidth}{@{\extracolsep{\fill}}lrrrrrc@{}}
\toprule
Code & $n$ & $h$ & $R$ & $W$ & $w$ & $d_Q$\\
\midrule
B            &  9216 & 32 & 288 & 26 & 28 & 28\\
D            &  9216 & 32 & 288 & 22 & 24 & 24\\
Kasai C10    &  9216 & 32 & 288 & 20 & 22 & 22\\
Affine       & 10800 & 20 & 540 & 18 & 20 & 20\\
Left--right  & 10800 & 45 & 240 & 22 & 24 & 24\\
Kasai affine & 18432 & 64 & 288 & 26 & 48 & 28--48\\
\bottomrule
\end{tabular*}
\end{table}

For B the two searches through weight 26 recorded $4850+4858=9708$ kernel words. For the code of length 18432 the corresponding count was $4989+5068=10057$. Binary elimination verified that all these words were stabilizers. We checked the root lists against the coordinate orbits and verified the witnesses separately. These checks do not repeat the enumeration.

\subsection{Configuration census at the reduced size}
The following calculation concerns the selection of B and D in Section~\ref{sec:fixed}. It uses the reduced arrays and is separate from the full length certificates.

At $q=384$ we enumerated inclusion-minimal nonempty kernel supports of weight at most 12 for both check matrices of each of the 41 representatives. We retained a support when its word lay outside the row space of the opposite check matrix. Counting each representative and check side separately gives 18,496 words, of which 2,560 meet a check in four positions. When we omit the representative and count each pair consisting of the check side and the sorted support only once, we obtain 16,064 records. This count does not include a choice of pairings.

To see how a support can occur for other translations, write $384=128\cdot3$. We keep the block columns and the within block coordinates modulo 128 fixed and allow the residues modulo 3 to vary. In each block row we group positions having the same check index modulo 128. If a group contains exactly two positions, they must have equal check indices modulo 3. For a group of four positions, all three pairings are allowed. For example, labelling the positions $1,2,3,4$, we test
\[
 (12)(34),\qquad (13)(24),\qquad (14)(23).
\]
It suffices for one pairing to give equal check indices modulo 3 within each pair. This covers both a single check meeting all four positions and two checks meeting two positions each. A group of four modulo 128 can therefore arise even when every occupied check at size 384 meets only two positions.

For each record we collect the translations for which the prescribed block columns and residues modulo 128 occur in a retained support. We can recover this set directly from the census by taking the union of the equivalence classes of all representatives with the same check side and the same multiset of pairs $(j,y\bmod128)$. Indeed, the coordinate relabelings preserve these pairs and map the opposite row space onto the corresponding row space. This also gives an independent check of the sets obtained by allowing all pairings and requiring distinct positions.

On each side the resulting sets give 24 distinct subspaces of $\F_3^6$, verified by testing closure under addition and membership of zero. Of these, ten are maximal under inclusion \emph{among the 24 sets on that side}. Table~\ref{tab:bad} lists these ten systems for each side. Their union contains 513 translations on each side and 657 across both sides. Thus 72 choices avoid both bad sets. These form four equivalence classes of size 18. Two of them, represented by $010111$ and $010122$, fail \eqref{eq:girth768}. The remaining 36 assignments form precisely the equivalence classes of B and D. The overlap among the subspaces explains why the size condition of Proposition~\ref{prop:avoidance} was insufficient. The exact classification is for the quotient words through weight 12, not for all physical logicals. A translation avoids the bad sets precisely when at least one equation fails in each entry.
\begin{table}[!t]
\centering
\caption{Inclusion-maximal subspaces among the 24 obtained on each side modulo 3. Each six digit string gives the coefficients of one homogeneous equation in $\beta_0,\ldots,\beta_5$. All equations in an entry must hold.}
\label{tab:bad}
\begin{tabular}{ll}\toprule
$H_X$ kernel & $H_Z$ kernel\\\midrule
100221 & 100212\\
001002, 120000 & 001002, 120000\\
001020, 010200 & 012210, 102210\\
012210, 101202 & 000012, 001002\\
011220, 101220 & 011220, 102201\\
000012, 001002 & 001020, 010200\\
001020, 010221, 100200 & 001011, 010200, 100200\\
001011, 010200, 100200 & 001020, 010221, 100221\\
001020, 010212, 100212 & 000012, 012201, 101202\\
000012, 011202, 102201 & 001020, 010212, 100200\\
\bottomrule
\end{tabular}
\end{table}

\section*{Acknowledgments}
Generative AI tools were used to assist with drafting and editing the manuscript and with computational research support. 

\end{document}